\documentclass[12pt]{article}
\usepackage{amsmath,amssymb,amsthm,amsxtra,overpic,bbm,bm,epsfig,subfigure}
\usepackage{hyperref}
\usepackage{color}
\usepackage{stackengine} 
\usepackage{multirow}
\usepackage{slashed}
\usepackage{booktabs} 
\usepackage{float}
\usepackage{enumitem}

\begin{document}
\vspace{0.2cm}

\begin{center}
{\Large\bf Probing reheating temperature in non-thermal leptogenesis from inflaton decay}
\vspace{0.2cm}
\end{center}
\vspace{0.2cm}

\begin{center}
{\bf Xinyi Zhang}~$^{a,b,c,d}$~\footnote{Email: zhangxy@hbu.edu.cn}\\
\vspace{0.2cm}
$^a$ {\em \small Department of Physics, Hebei University, Baoding, 071002, China}\\
$^b$ {\em \small Hebei Key Laboratory of High-precision Computation and Application of Quantum Field Theory, Baoding, 071002, China}\\
$^c$ {\em \small Hebei Research Center of the Basic Discipline for Computational Physics, Baoding, 071002, China}\\
$^d$ {\em \small SISSA, International School for Advanced Studies, Via Bonomea 265, 34136 Trieste, Italy}
\end{center}

\vspace{0.5cm} 
\begin{abstract}
    Non-thermal leptogenesis via direct inflaton couplings to right-handed neutrinos (RHNs) naturally connects inflation, baryogenesis, and neutrino physics, offering a minimal framework for describing the early history of the universe. In this work, we extend our previous studies to include contributions from all three generations of RHNs, as is generally necessary in the absence of significant washout. We systematically classify the possible decay scenarios, analyze the corresponding cosmological evolution, and derive analytical expressions for the resulting baryon yields. We demonstrate that compatibility with neutrino oscillation data excludes both the fully delayed-decay scenario and the mixed-decay scenario involving two delayed RHNs and one promptly decaying RHN, even before requiring agreement with the observed baryon yield. For the remaining viable scenarios, we determine the allowed ranges of the reheating temperature through numerical optimization and identify the physical constraints governing their boundaries. We find substantial differences in the viable parameter space compared with the single-generation treatment, highlighting the importance of accounting for contributions from all three RHN generations. These results are obtained without specifying a particular inflationary potential or neutrino flavor model. Our findings establish a direct connection between neutrino oscillation observables and the cosmological evolution underlying non-thermal leptogenesis, providing a more realistic, phenomenologically consistent, and predictive framework that can be further tested through future cosmological observations and neutrino experiments.
\end{abstract}

\section{Introduction}

Extending the Standard Model (SM) with right-handed neutrinos (RHNs) provides a natural explanation for the smallness of neutrino masses through the type-I seesaw mechanism~\cite{Minkowski:1977sc,Yanagida:1979as,Mohapatra:1980yp}. The CP- and lepton-number-violating decays of RHNs can generate a lepton asymmetry, which is subsequently partially converted into a baryon asymmetry through SM sphaleron processes. This mechanism, known as leptogenesis~\cite{Fukugita:1986hr}, offers an explanation for the observed baryon asymmetry of the universe, another outstanding puzzle in particle physics and cosmology alongside the origin of neutrino masses. This dual role makes RHNs a particularly well-motivated extension of the SM.

Leptogenesis has been extensively studied in the thermal scenario, in which RHNs are thermally produced and subsequently decay out of equilibrium (see, e.g., Refs.~\cite{Giudice:2003jh,Buchmuller:2004nz,Davidson:2008bu,Xing:2020ald,Bodeker:2020ghk} for reviews). Once RHNs attain thermal equilibrium, their distribution loses memory of the initial abundance. This reduced sensitivity to initial conditions is often regarded as an advantage of thermal leptogenesis. In contrast, when RHNs remain out of thermal equilibrium throughout their evolution, the resulting baryon asymmetry generally retains a dependence on their initial conditions. This is characteristic of non-thermal leptogenesis, in which RHNs can be produced through perturbative inflaton decays~\cite{Lazarides:1990huy,Campbell:1992hd,Kumekawa:1994gx,Asaka:1999yd,Asaka:1999jb,Jeannerot:2001qu,Asaka:2002zu,Allahverdi:2002gz,Senoguz:2003hc,Dent:2003dn,Fukuyama:2005us,Dent:2005gx,Panotopoulos:2006wj,Senoguz:2007hu,Hahn-Woernle:2008tsk,Fukuyama:2010hh,Pallis:2011ps,Pallis:2011gr,Pallis:2012iw,SravanKumar:2018tgk,Croon:2019dfw,Barman:2021tgt,Ghoshal:2022fud,Ghoshal:2022kqp,Zhang:2023oyo,You:2024hit,Han:2024qbw,Zhang:2025jfh,Datta:2025wfh,Bernal:2026lpr}, non-perturbative preheating~\cite{Giudice:1999fb,Garcia-Bellido:2001dqy,Antusch:2018zvu,Deng:2026fcx}, gravitational production~\cite{Bernal:2021kaj,Co:2022bgh,Barman:2022qgt,Feiteira:2025phi,Chowdhury:2026zox}, or phase transition~\cite{Huang:2022vkf,Cataldi:2024pgt,Ghoshal:2026hev}. Rather than being a drawback, the sensitivity to initial conditions in non-thermal scenarios provides an opportunity to probe the underlying production processes and, more broadly, the physics of the early universe.

Cosmic inflation, an epoch of nearly exponential expansion in the early universe, is widely accepted as a compelling paradigm for resolving the flatness and horizon problems. Observational constraints on primordial tensor perturbations place an upper bound on the inflationary Hubble scale $H_\text{I}$ of order $10^{13}\,\mathrm{GeV}$, while considerable uncertainties remain regarding the underlying inflationary dynamics. The subsequent reheating epoch, which connects the end of inflation to the onset of radiation domination, inherits these uncertainties and remains even less constrained. Meanwhile, accommodating the observed small neutrino masses through the type-I seesaw mechanism naturally allows for a heavy-neutrino mass scale around $10^{13}\,\mathrm{GeV}$ for appropriate Yukawa couplings. The proximity of these two characteristic scales has motivated extensive investigations into possible connections between inflation and neutrino physics~\cite{Murayama:1993xu,Ellis:2003sq,Antusch:2010mv,Khalil:2012nd,Nakayama:2013nya,Evans:2015mta,Nakayama:2016gvg,Zhang:2023oyo,You:2024hit,Han:2024qbw,Zhang:2025jfh,Chowdhury:2026zox,Bernal:2026lpr}. 

For a gauge-singlet inflaton, a direct coupling between the inflaton and RHNs is not only well motivated and gauge invariant but also establishes a natural connection between the poorly constrained reheating dynamics and the experimentally accessible neutrino sector. In this framework, RHNs account for the observed light-neutrino masses through the seesaw mechanism and can generate the baryon asymmetry through leptogenesis following their production during reheating. Neutrino observables and the observed baryon asymmetry can thus provide complementary constraints on the reheating temperature, offering a way to probe the physics of the early universe through neutrino physics and cosmological observations.
In Ref.~\cite{Zhang:2023oyo}, we demonstrated that non-thermal leptogenesis from inflaton decay substantially enlarges the viable parameter space compared with thermal leptogenesis. In Ref.~\cite{Zhang:2025jfh}, we showed that neutrino reheating establishes a direct connection between the baryon asymmetry and the primordial scalar spectral index. In the present work, we extend our previous studies to include three generations of RHNs, allowing us to consistently incorporate neutrino oscillation data in constraining and testing this framework.

In non-thermal leptogenesis with negligible washout, the contributions from all RHN generations should in principle be taken into account, even for a hierarchical heavy-neutrino mass spectrum. This is in contrast to thermal leptogenesis, where $N_1$-dominated leptogenesis provides a well-motivated benchmark for hierarchical mass spectra, since the lepton asymmetries generated by heavier RHNs can be subsequently washed out by lepton-number-violating interactions involving lighter RHNs, particularly the lightest species $N_1$. In the standard $N_1$-dominated regime, the final surviving asymmetry is therefore predominantly generated by the out-of-equilibrium decays of $N_1$.
The same lepton-number-violating interactions responsible for washout can also drive RHNs toward thermal equilibrium and must therefore be sufficiently suppressed in the non-thermal regime considered here. Consequently, the lepton asymmetries generated by the CP-violating decays of all three RHN mass eigenstates can survive and contribute to the final baryon asymmetry.
Furthermore, in the flavored regime of thermal leptogenesis, the individual flavor asymmetries depend on the light-neutrino mixing parameters, while flavor-dependent washout affects their respective contributions to the final baryon asymmetry. In contrast, in non-thermal leptogenesis with negligible washout, the individual flavor asymmetries contribute without differential suppression, and their sum recovers the unflavored CP asymmetry. Consequently, the final baryon yield remains independent of the light-neutrino mixing parameters, even in the flavored regime where the relevant charged-lepton Yukawa interactions are in thermal equilibrium.
%

Incorporating the contributions from all three RHN generations is not merely a straightforward generalization of the single-generation case. Depending on the heavy-neutrino masses and interaction strengths, several distinct cosmological evolution histories are possible. Compatibility with the measured neutrino mass-squared differences alone excludes both the fully delayed-decay scenario and the mixed-decay scenario involving two delayed RHNs and one promptly decaying RHN. For the remaining viable mixed-decay scenario involving a single delayed RHN, we analyze the cosmological evolution and derive analytical expressions for the baryon yield in each of the three possible branches.

Given the substantial uncertainties surrounding inflation and the subsequent reheating epoch, the dynamics connecting the end of inflation to the onset of radiation domination remain highly model-dependent. Consequently, the reheating temperature is poorly constrained, apart from a robust lower bound imposed by the requirement of successful Big Bang nucleosynthesis (BBN). We determine the allowed ranges of the reheating temperature through numerical optimization for both the instantaneous-decay scenario and the three branches of the delayed-$N_1$ scenario. Our results exhibit notable differences from those of the single-generation treatment. 
We further identify the physical constraints governing the reheating-temperature envelopes and explain their dependence on the heavy-neutrino mass spectrum. These results are obtained by combining neutrino oscillation data, the observed baryon asymmetry, and the physical constraints inherent in the framework, without specifying a particular inflationary potential or neutrino flavor model.

This work is organized as follows. In Sec.~\ref{sec:nt-general}, we systematically investigate non-thermal leptogenesis with three generations of RHNs. We first specify the non-thermalization conditions in Sec.~\ref{sec:ntcondition}, review the non-thermal limits in the single-generation case in Sec.~\ref{sec:ntlimits}, and classify the possible decay scenarios in the three-generation case in Sec.~\ref{sec:nt-3gen}. The cosmological evolution and the resulting baryon yields in the mixed-decay scenario with one delayed RHN are discussed in Sec.~\ref{sec:DelayedN1}, where we identify three possible branches. The numerical investigations of the instantaneous-decay and delayed-$N_1$ scenarios are presented in Secs.~\ref{sec:InstanDecay} and \ref{sec:delayedN1-numeric}, respectively, including the definition of the parameter space, the relevant physical constraints, the numerical methods, and the results. Finally, we present our conclusions in Sec.~\ref{sec:conclusion}.

\section{Non-thermal leptogenesis with three generations of RHNs}\label{sec:nt-general}

\subsection{Non-thermalization condition}\label{sec:ntcondition}
Fully non-thermal means the asymmetry comes only from the RHNs while the bath playing no significant role in producing or washing it out. It is realized by requiring the non-thermally generated RHNs keep out-of-equilibrium afterwards. More specifically, RHNs are required not to enter thermal equilibrium before they decay. For the most general type-I seesaw leptogenesis, thermalization of RHNs needs both $M_N < T_\mathrm{RH}$ and $K\geq 1$ \cite{Giudice:1999fb}, where $K=\Gamma_N/H(M_N)$ is the decay parameter (also referred to as washout parameter) for the RHNs, characterizing the ratio of the RHN decay rate to the Hubble expansion rate at $T=M_N$. Violation any one of these two condition makes RHNs thermalization impossible, namely, the non-thermalization conditions are 
\begin{align}
\left(M_N> T\right) \lor \left(K\ll 1 \right)\,, \label{eq:ntcondition}
\end{align}
where $T$ denotes the temperature of the thermal bath. For instantaneous reheating, we may identify $T$ with the reheating temperature $T_{\mathrm{RH}}$. In the case of non-instantaneous reheating, however, the competition between Hubble expansion and energy transfer from the inflaton to radiation can lead to a maximum bath temperature $T_\text{max}$ that exceeds the temperature at the completion of reheating~\cite{Chung:1998rq}. In this case, we adopt $T_{\mathrm{max}}$ as the characteristic temperature when assessing RHN thermalization.
The non-thermalization conditions in Eq.~\eqref{eq:ntcondition} encompasses two distinct mechanisms: weak Yukawa interactions characterized by $K\ll 1$, and suppressed thermal production when the bath temperature is well below the RHN mass, $T< M_N$.

Processes that can thermalize RHNs include decays and inverse decays, as well as $\Delta L=1$ scatterings involving RHNs as external states. These processes can also contribute to the washout of the lepton asymmetry. In the minimal type-I seesaw model, all these processes are governed by the neutrino Yukawa couplings. Consequently, the weak-washout condition $K\ll1$ suppresses not only decays and inverse decays but also the corresponding $\Delta L=1$ scatterings, thereby preventing efficient thermalization of RHNs as well as washout of lepton asymmetry through these interactions. This provides a mechanism for maintaining non-thermal RHN evolution even when $M_N<T$, where thermal production is not necessarily Boltzmann suppressed. 

When the plasma temperature satisfies $T< M_N$, the equilibrium RHN number density is exponentially suppressed, $n_N^{\mathrm{eq}}\propto e^{-M_N/T}$. Consequently, the thermal production of RHNs through inverse decays and $\Delta L=1$ scatterings is strongly suppressed, preventing efficient thermalization and suppressing the associated washout processes. Physically, the typical energies of particles in the thermal bath, of order $T$, are insufficient to produce such heavy RHNs, although production remains possible through the exponentially suppressed high-energy tail of the thermal distribution. When $M_N\gg T$ throughout the relevant thermal history, the production of on-shell RHNs from the thermal bath is exponentially suppressed, allowing non-thermal evolution even for $K\gg1$.

$\Delta L=2$ processes can occur through virtual RHN exchange, without producing an on-shell RHN. Consequently, they are not Boltzmann suppressed even when $T\ll M_N$. Requiring $\Delta L=2$ process out of equilibrium puts the following condition on the bath temperature~\cite{Davidson:2008bu} 
\begin{align}
T < \pi^3\sqrt{\frac{\pi g_*}{45}} \frac{v^4}{m_\text{pl}m_\text{min}^2} \sim 6\times 10^{13} ~\text{GeV}\left(\frac{0.01 ~\text{eV}}{m_\text{min}} \right)^2\,, \label{eq:TlimitOfDL2}
\end{align}
where $v\simeq 174$ GeV, $m_\text{pl}$ is the Planck mass, $m_\text{min}$ is the lightest neutrino mass. In a type-I seesaw model with a single RHN generation, the condition $K\ll1$ suppresses the $\Delta L=2$ scattering processes. However, in the three-generation seesaw model, the total $\Delta L=2$ washout receives contributions from all RHN species and is not necessarily suppressed when only a subset of the decay parameters satisfies $K\ll1$. Therefore, both non-thermalization criteria in Eq.~\eqref{eq:ntcondition} must be supplemented by this additional condition to ensure that the RHNs remain out of thermal equilibrium and that washout effects are sufficiently suppressed.

\subsection{Non-thermal limits in one RHN generation}\label{sec:ntlimits}
We consider the inflaton couples directly only to RHNs, and the universe is subsequently reheated through their decays. In non-thermal type-I seesaw leptogenesis with a single RHN generation contribution, the resulting baryon yield is given by
\begin{align}
Y_\mathrm{B}^{}= \displaystyle \frac{c_\mathrm{sph}}{s} \epsilon n_N \,,\label{eq:YBgeneral}
\end{align}
where $s=g_*(2\pi^2/45) T^3$ is the entropy density, $c_\mathrm{sph}^{}=28/79$ is the sphaleron conversion factor relating the $\mathrm{B}-\mathrm{L}$ asymmetry to the baryon asymmetry, $\epsilon$ denotes the CP asymmetry generated by RHN decays, and $n_N^{}$ is the number density of RHNs contributing to the net lepton asymmetry. Evaluating $n_N$ for different cosmological evolution histories yields readily applicable analytical estimates of the baryon yield. Detailed derivations can be found in Ref.~\cite{Zhang:2023oyo}; here, we summarize only the resulting expressions.

The reheating dynamics can be classified according to the relative magnitudes of the inflaton and RHN decay rates, $\Gamma_\phi$ and $\Gamma_N$, respectively. In the regime $\Gamma_N\gg\Gamma_\phi$, referred to as the instantaneous RHN decay scenario, the RHNs decay promptly after production, and the resulting baryon yield can be evaluated at the reheating temperature $T_{\mathrm{RH}}$ as follows:
\begin{align}
Y_\mathrm{B}^{}= \displaystyle \frac{3}{2} c_\mathrm{sph}^{}\epsilon \frac{T_\mathrm{RH}^{}}{M_\phi^{}}\;. \label{eq:YBdecay}
\end{align}
In contrast, the regime $\Gamma_N\ll\Gamma_\phi$ corresponds to delayed RHN decay, in which case the final baryon yield is evaluated at the RHN decay temperature $T_*$ and is given by
\begin{align}
Y_\mathrm{B}^{}&=\displaystyle \frac{3}{4} c_\mathrm{sph}^{}\epsilon\frac{T_*^{}}{M_{N}} \label{eq:YBNdom} \;.
\end{align}
Here, $T_*$ denotes the temperature of the radiation bath following RHN decay, which effectively serves as the reheating temperature when the RHNs dominate the energy density of the universe before decaying.

Further considering the limits of large and small $K$, we identify three distinct non-thermal regimes~\cite{Zhang:2023oyo}:
\begin{enumerate}
  \item The {\it ``instantaneous reheating"} limit: $\Gamma_N^{} \gg \Gamma_\phi^{}$, $K \ll 1$.
\item The {\it ``strongly non-thermal RHNs"} limit: $\Gamma_N^{} \gg \Gamma_\phi^{}$, $K \gg 1$. 
\item The {\it ``RHN dominance"} limit: $\Gamma_N^{} \ll \Gamma_\phi^{}$, $K \ll 1$. 
\end{enumerate}
When $\Gamma_N^{} \ll \Gamma_\phi^{}$ and $K \geq 1$, the RHNs may thermalize through their interactions with the thermal bath. In this case, the baryon yield generally needs to be determined by solving the coupled Boltzmann equations.

\begin{figure}[t!]
\centering
\includegraphics[width=0.85\textwidth]{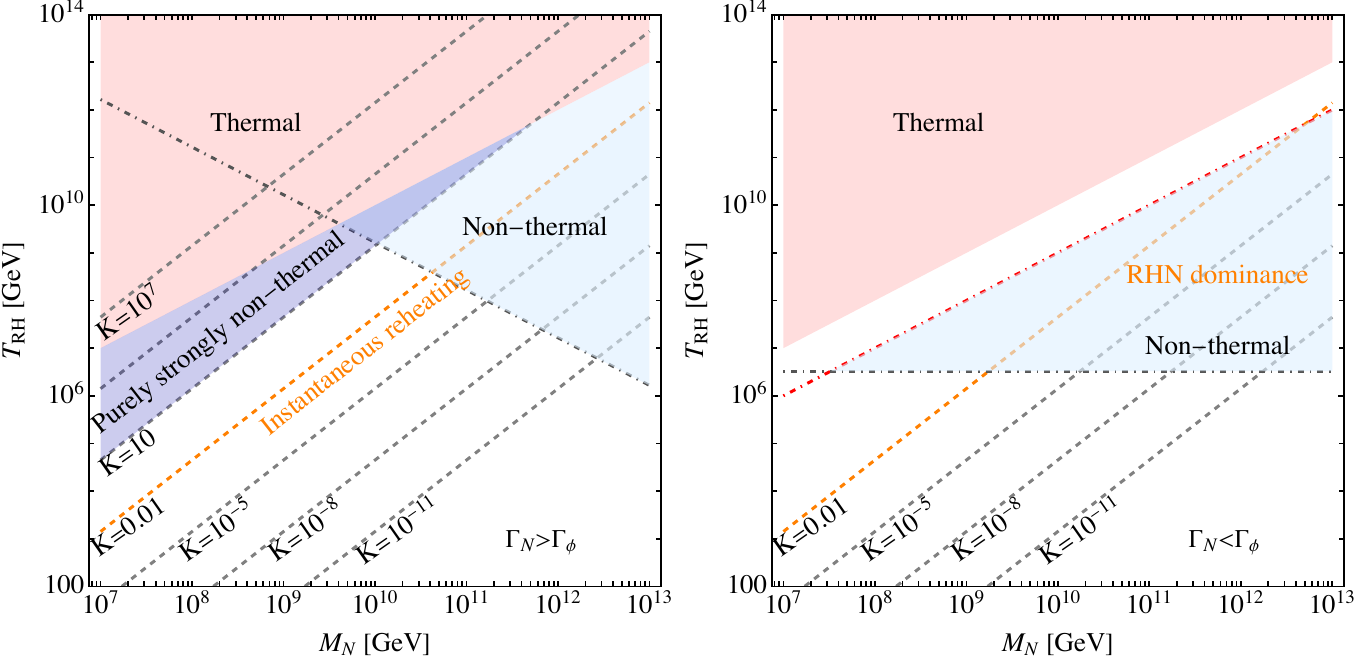}
\caption{Illustration of the three non-thermal limits in the $T_{\mathrm{RH}}$--$M_N$ plane. The light-red shaded region corresponds to $T_{\mathrm{RH}}>M_N$, where RHNs may thermalize for sufficiently large $K$, while the light-blue region denotes the parameter space for non-thermal leptogenesis consistent with the observed baryon yield. The dashed lines indicate $T_{\mathrm{eq}}(M_N,K)$, defined by $\Gamma_\phi=\Gamma_N$, for representative values of $K$.
The left panel shows the two non-thermal limits satisfying $\Gamma_N>\Gamma_\phi$. The strongly non-thermal RHN limit extends below the dashed line corresponding to large $K$, subject to $T_{\mathrm{RH}}<M_N$. In particular, the purple-shaded region is accessible exclusively in this limit. The orange dashed line marks $K=0.01$, which we adopt as the upper boundary of the $K\ll1$ regime. The instantaneous-reheating limit is therefore confined to the region below this line. The dot-dashed line represents the lower bound on $T_{\mathrm{RH}}$ obtained by requiring the observed baryon yield with the CP asymmetry saturating the Davidson--Ibarra bound.
The right panel shows the non-thermal limit satisfying $\Gamma_N<\Gamma_\phi$, namely, the RHN dominance limit, which extends above the dashed line corresponding to small $K$. The upper boundary of the light-blue region is determined by $K=0.01$, while its lower boundary is again obtained by requiring the observed baryon yield with the CP asymmetry saturating the Davidson--Ibarra bound.
}
\label{fig:4limits}
\end{figure}

In Fig.~\ref{fig:4limits}, we illustrate the three non-thermal limits in the $T_{\mathrm{RH}}$--$M_N$ plane. The light-red shaded region corresponds to $T_{\mathrm{RH}}>M_N$, where RHNs may thermalize for $K\gtrsim1$. The dashed lines indicate $T_{\mathrm{eq}}(M_N,K)$ for benchmark values of $K$, defined by the equality $\Gamma_\phi=\Gamma_N$. For a given value of $K$, the corresponding dashed line represents the upper temperature boundary for $\Gamma_N>\Gamma_\phi$ and the lower temperature boundary for $\Gamma_N<\Gamma_\phi$.
In the left panel, we show the two non-thermal limits satisfying $\Gamma_N>\Gamma_\phi$, where the region associated with a larger $K$ encompasses that associated with a smaller $K$. Consequently, the purple-shaded region is accessible exclusively in the strongly non-thermal RHN limit, which also covers the entire light-blue region. The yellow dashed line corresponds to $K=0.01$, which we adopt as the upper boundary of the $K\ll1$ regime. The instantaneous reheating limit is therefore confined to the region below this line.
In the right panel, we show the remaining non-thermal limit satisfying $\Gamma_N<\Gamma_\phi$, namely, the RHN dominance limit. In this case, the region associated with a smaller $K$ encompasses that associated with a larger $K$. The RHN dominance limit extends from the dashed line corresponding to small $K$ up to the maximum reheating temperature determined by the imposed upper bound on $K$.

The light-blue shaded region represents the viable parameter space for non-thermal leptogenesis consistent with the observed baryon yield. In the left panel, where $\Gamma_N>\Gamma_\phi$, the reheating temperature is determined by inflaton decay. From the baryon yield in Eq.~\eqref{eq:YBdecay}, the lower bound on the reheating temperature corresponds to the maximum attainable CP asymmetry, which we estimate using the Davidson-Ibarra bound~\cite{Davidson:2002qv},
\begin{align}
|\epsilon|\leq\frac{3}{16\pi}\frac{M_Nm_\text{atm}}{v^2}\,, 
\label{eq:DIbound}
\end{align}
where $m_\text{atm}$ is the square root of the atmospheric neutrino mass-squared difference measured in oscillation experiments.
In the right panel, where $\Gamma_N<\Gamma_\phi$, the reheating temperature in the RHN dominance limit is given by $T_\text{RH}=\sqrt{K}M_N$. The baryon yield in Eq.~\eqref{eq:YBNdom} can therefore be rewritten as
\begin{align}
Y_\mathrm{B}=\frac{3}{4}c_\mathrm{sph}\epsilon\sqrt{K}\,.
\end{align}
The minimum value of $K$ required to reproduce the observed baryon yield is determined by the maximum attainable CP asymmetry, again estimated using the Davidson--Ibarra bound in Eq.~\eqref{eq:DIbound}. This sets the lower boundary of the reheating temperature, while the imposed upper bound on $K$ determines its upper boundary.

The viable parameter space shown in Fig.~\ref{fig:4limits} should, however, be interpreted with caution. In the absence of washout, the contributions from all RHN generations should in principle be taken into account, and an $N_1$-only description of non-thermal leptogenesis is generally not justified. As we demonstrate in the following sections, incorporating the contributions from all three RHN generations and imposing the relevant physical constraints substantially modifies the viable parameter space.

\subsection{Non-thermal scenarios in three RHN generations}\label{sec:nt-3gen}
We now extend our discussion to the type-I seesaw model with three generations of RHNs, including their direct couplings to the inflaton. The relevant Lagrangian is given by
\begin{align}
\mathcal{L} \supset -\frac{1}{2}M_\phi^2\phi^2-
\left[\frac{1}{2}M_{ij}\overline{N_i^c}N_j + Y_{\alpha i}\overline{L_\alpha}\tilde{H}N_i +\frac{1}{2}y_\phi \phi \overline{N_i^c} N_i+ \text{h.c.}\right]\,,
\end{align}
where we assume a universal coupling of the inflaton to all three RHNs. 
The total inflaton decay width is given by $\Gamma_\phi=\sum_i \Gamma (\phi \rightarrow N_i N_i)$,
where
\begin{align}
\Gamma(\phi \rightarrow N_i N_i)= \frac{y_{\phi}^2 M_\phi}{16\pi}\left( 1- \frac{4M_i^2}{M_\phi^2}\right)^{3/2}\,.
\end{align}
The corresponding branching ratio is defined as $B_i=\Gamma(\phi \rightarrow N_i N_i)/\Gamma_\phi$, with $\sum_i B_i=1$. 
The RHNs subsequently decay into leptons and Higgs bosons, with their rest-frame decay rates given by
\begin{align}
\Gamma_{N_i}^{0}=\displaystyle \frac{\left(Y^\dagger Y \right)_{ii}^{}}{8\pi } M_i  \;.\label{eq:GammaNNt}
\end{align}
The effective decay width of a non-thermally produced RHN, accounting for Lorentz time dilation, is given by
\begin{align}
\Gamma_{N_i}
=\Gamma_{N_i}^{0}\frac{M_i}{E_{N_i}}
=\Gamma_{N_i}^{0}\frac{2M_i}{M_\phi}\,,
\label{eq:GammaNeff}
\end{align}
where the second equality applies at production, with $E_{N_i}=M_\phi/2$. For nonrelativistic RHNs, $\Gamma_{N_i}\simeq\Gamma_{N_i}^{0}$, whereas for relativistic RHNs, $\Gamma_{N_i}<\Gamma_{N_i}^{0}$. At later times, the effective decay width is determined by the first equality, using the instantaneous RHN energy $E_{N_i}$, which evolves due to cosmological redshifting.
For each RHN generation, we define a decay parameter $K_i=\Gamma_{N_i}^{0}/H(T=M_i)$.

With three generations of RHNs, the decay dynamics can be classified into three broad scenarios:
\begin{itemize}
    \item \textbf{Instantaneous decay:}
    All three RHN species decay promptly after production,
    requiring
    $\min\{\Gamma_{N_1},\Gamma_{N_2},\Gamma_{N_3}\}
    \gg \Gamma_\phi$,
    irrespective of the values of $K_i$.

    \item \textbf{Delayed decay:}
    All three RHN species undergo delayed decays,
    characterized by\\
    $\max\{\Gamma_{N_1},\Gamma_{N_2},\Gamma_{N_3}\}
    \ll \Gamma_\phi$,
    together with $K_i\ll 1$ for all three species.
    The former condition ensures that the RHNs decay
    significantly later than the inflaton, while the
    latter suppresses washout processes and helps maintain
    out-of-equilibrium evolution.

    \item \textbf{Mixed decay:}
    Both instantaneous and delayed decays occur,
    with two possible configurations:\\
    (i) one delayed species and two promptly decaying
    species; \\
    (ii) two delayed species and one promptly decaying
    species.
\end{itemize}

In the first scenario, where all three RHN species decay instantaneously, the resulting baryon yield can be obtained by a straightforward generalization of the single-RHN expression in Eq~\eqref{eq:YBdecay} 
\begin{align}
Y_\text{B}=\frac{3}{2} c_\text{sph} \frac{T_\text{RH}}{M_\phi}\sum_i \epsilon_i B_i = \frac{3}{2} c_\text{sph} \frac{T_\text{RH}}{M_\phi}\epsilon_\text{eff}\,,\label{eq:YBdecay3}
\end{align}
where $\epsilon_i$ is the CP asymmetry associated with the decay of $N_i$ and $\epsilon_\text{eff}\equiv\sum_i\epsilon_i B_i $. 
In conventional thermal leptogenesis with a hierarchical heavy-neutrino spectrum, the lepton asymmetries generated by heavier RHNs can be subsequently washed out by lepton-number-violating interactions involving lighter RHNs, particularly the lightest species $N_1$. In the standard $N_1$-dominated regime, the final surviving asymmetry is therefore predominantly generated by the out-of-equilibrium decays of $N_1$.
In contrast, non-thermal leptogenesis can strongly suppress such washout processes when the previously discussed non-thermalization and washout conditions are satisfied. Consequently, the lepton asymmetries generated by the CP-violating decays of all three RHN mass eigenstates can survive and contribute to the final baryon asymmetry.

The second and third scenarios involve the weak-washout condition $K_i\ll 1$ for the delayed-decaying RHN species, which imposes nontrivial constraints on the model parameter space. We therefore first examine the allowed range of $K_i$ before proceeding to the calculation of the corresponding baryon yields.

We rewrite the decay parameter
\begin{align}
K_i=\frac{\Gamma_{N_i}^{0}}{H(M_i)}&=\frac{1}{8\pi} \frac{1}{1.66 \sqrt{g_*}}\frac{m_\text{pl}}{M_i }\left(Y^\dagger Y \right)_{ii}^{} \nonumber\\
&= \frac{1}{8\pi} \frac{1}{1.66 \sqrt{g_*}}\frac{m_\text{pl}}{v^2 } \sum_j m_j |R_{ji}|^2 \nonumber\\
&\equiv \frac{\tilde{m}_i}{m_*}\,,\label{eq:Ki}
\end{align}
where we have used $H\simeq 1.66\sqrt{g_*}T^2/m_\text{pl}$. The definition of $K_i$ in Eq.~\eqref{eq:Ki} shows that each decay parameter is a weighted sum of the light-neutrino masses $m_j$, normalized by $m_*$. The weight associated with each $m_j$ is given by $|R_{ji}|^2$, the squared modulus of the corresponding element in the $i$-th column of the Casas–Ibarra matrix $R$. In the penultimate equality, we have employed the Casas–Ibarra parametrization of the neutrino Yukawa coupling matrix~\cite{Casas:2001sr}
\begin{align}
Y = \frac{i}{v} U\,\sqrt{D_\nu}\, R\, \sqrt{D_N}\,,\label{eq:Y-CI}
\end{align}
where $D_\nu$ and $D_N$ are diagonal mass matrices for light and heavy neutrinos respectively; $U$ is the lepton mixing matrix and $R$ is a complex orthogonal matrix. The two dimensionful parameters appearing in the final expression of Eq.~\eqref{eq:Ki} are defined as~\cite{Plumacher:1997ru}
\begin{align}
\tilde{m}_i&=\sum_j m_j |R_{ji}|^2\,, \\
m_*&=\frac{8\pi (1.66) \sqrt{g_*} v^2}{m_\text{pl}}\simeq 1.1\times 10^{-3} ~\text{eV} \,.
\end{align}
For the former, the triangle inequality and the orthogonality condition $R^TR=I$ imply the following inequalities:
\begin{align}
\tilde{m}_i\geq m_\text{min}\sum_j  |R_{ji}|^2 \geq m_\text{min}|\sum_j  R_{ji}^2|=m_\text{min}\,.\label{eq:mtLowerBound}
\end{align}
From Eq.~\eqref{eq:mtLowerBound} we obtain a universal lower bound on the decay parameter of each RHN species:
\begin{align}
K_i \geq \frac{m_\text{min}}{m_*}\,. \label{eq:Ki-lowerBound}
\end{align}
The condition $K_i\ll 1$ therefore requires $m_{\mathrm{min}}\ll m_*$. In particular, imposing $K_i\lesssim 10^{-2}$ requires $m_{\mathrm{min}}\lesssim 10^{-5}~\mathrm{eV}$. Applying the orthogonality condition of the $R$ matrix to each row, we obtain
\begin{align}
\sum_i K_i=\frac{1}{m_*}\sum_j m_j \sum_i |R_{ji}|^2\geq \frac{1}{m_*}\sum_j m_j \,.
\end{align}
Using the neutrino mass-squared differences measured in oscillation experiments, we obtain the following numerical lower bounds on the sum of the decay parameters, $\sum_i K_i$, for the two light-neutrino mass orderings:
\begin{align}
\sum_i K_i \geq 55.05  \quad\text{(NO)}\,,~
\sum_i K_i \geq 92.76  \quad\text{(IO)}\,.\label{eq:sumKi-lowerBound}
\end{align}
Here, NO (IO) denotes the normal (inverted) mass ordering of light neutrinos.
A stronger lower bound can also be derived for the sum of any two decay parameters,
\begin{align}
K_i +K_j \geq \frac{m_{(1)}+m_{(2)}}{m_*}=\left\{
\begin{array}{l}
    8.11 ~\quad\text{(NO)}\,, \\
    46.03\quad\text{(IO)} \,,
\end{array}
\right. \label{eq:sumKi-pair}
\end{align}
where $m_{(1)}<m_{(2)}<m_{(3)}$ denote the light-neutrino masses arranged in ascending order. 

Combining Eqs.~\eqref{eq:Ki-lowerBound}, \eqref{eq:sumKi-lowerBound}, and \eqref{eq:sumKi-pair} we draw two conclusions: (1) all three decay parameters cannot simultaneously satisfy $K_i\ll1$, thereby excluding the fully delayed-decay scenario under the imposed weak-washout conditions; and (2) even two decay parameters cannot simultaneously satisfy $K_i\ll1$, ruling out the mixed-decay configuration with two delayed RHN species. Both exclusions follow from the current neutrino oscillation data.
The first configuration of the third scenario, involving two promptly decaying RHNs and one delayed RHN, is compatible with the lower bounds on both the individual $K_i$ and their sum.

For definiteness, we parameterize the heavy
neutrino mass spectrum as
\begin{align}
M_1 (1, r_2, r_3),\quad r_j=M_j/M_1,\quad 1<r_2<r_3\,.\label{eq:HNmassSpectrum}
\end{align}
With this choice of mass ordering, the remaining possible configuration can be specified by the following conditions:  $\Gamma_{N_1}\ll\Gamma_\phi<\min\left\{\Gamma_{N_2},\Gamma_{N_3}\right\}$ and $K_1\ll1$. 
It is worth noting that a hierarchy in the heavy neutrino masses does not necessarily imply the same hierarchy in their decay widths. Nevertheless, since $\Gamma_{N_i}^0=K_i H(M_i)$, the mass-ordered decay configurations provide a natural choice when the delayed species are also required to satisfy $K_i\ll1$.
Another point is that delayed decay ($\Gamma_{N_i}\ll \Gamma_\phi$) alone does not guarantee non-thermal evolution. The interactions responsible for thermalization must also be sufficiently suppressed. This can be achieved by imposing $K_i\ll1$ and $M_1>T$, together with the condition in Eq.~\eqref{eq:TlimitOfDL2} to suppress $\Delta L=2$ washout processes. Otherwise,
even a long-lived RHN species may approach thermal equilibrium through inverse decays and scattering processes, necessitating a full Boltzmann treatment.

To summarize, the viability of the three broad scenarios is as follows:
\begin{itemize}
    \item \textbf{Instantaneous decay:}
    Allowed, with the resulting baryon yield given by Eq.~\eqref{eq:YBdecay3}.

    \item \textbf{Delayed decay:}
    Excluded by current neutrino oscillation data.

    \item \textbf{Mixed decay:}\\
    (i) One delayed RHN: Allowed; \\
    (ii) Two delayed RHNs: Excluded by current neutrino oscillation data.
\end{itemize}
The cosmological evolution and resulting baryon yields in the mixed-decay scenario with one delayed RHN will be examined in the following subsection.

\subsection{One delayed RHN}\label{sec:DelayedN1}

We first derive the condition under which the delayed-decaying $N_1$ species dominates the energy density of the universe. Immediately after inflaton decay and the prompt decays of $N_2$ and $N_3$, we have
\begin{align}
\rho_R= (B_2+B_3)\rho_\phi \equiv B_\text{ins}\rho_\phi,\quad T_\text{ins}=B_\text{ins}^{1/4} T_\phi,\quad n_{N_1}=\frac{2B_1\rho_\phi}{M_\phi}\,,
\end{align}
where $T_\phi$ denotes the temperature associated with inflaton decay, and $T_\text{ins}$ is the temperature of the radiation bath produced by the instantaneous decays of $N_2$ and $N_3$.
The $N_1$ yield at this time is 
\begin{align}
Y_{N_1}=\frac{n_{N_1}}{s}=\frac{3}{2} \frac{B_1}{B_\text{ins}^{3/4}}\frac{T_\phi}{M_\phi}\,,
\end{align}
where we have used $s=4\rho_R/(3T_\text{ins})$. Before appreciable $N_1$ decay occurs, this yield remains conserved. $N_1$ may be produced either relativistically or nonrelativistically. If produced relativistically with $B_1<B_{\mathrm{ins}}$, $N_1$ must become nonrelativistic before its energy density can overtake that of radiation. In contrast, for $B_1\geq B_{\mathrm{ins}}$, $N_1$ already dominates the total energy density at production, and an $N_1$-dominated matter phase requires that it decay only after becoming nonrelativistic. Once $N_1$ is nonrelativistic, the ratio of its energy density to that of radiation can be expressed as
\begin{align}
\frac{\rho_{N_1}}{\rho_R}=M_1Y_{N_1} \left.\frac{s}{\rho_R}\right|_T=\frac{4M_1Y_{N_1}}{3T}\,.\label{eq:rhoRatio}
\end{align}
Therefore, the temperature below which $N_1$ dominates the energy density of the universe is given by
\begin{align}
T_\text{dom}=\frac{2B_1}{B_\text{ins}^{3/4}}\frac{M_1}{M_\phi}T_\phi \,.
\end{align}
The existence of an $N_1$-dominated phase requires that $N_1$ decay only after its energy density has come to dominate that of the universe, namely
\begin{align}
T_{*1}  < T_\text{dom}\,,\label{eq:N1dom-T*}
\end{align}
where $T_{*1}$ denotes the temperature at which $N_1$ effectively decays. For nonrelativistic $N_1$, this temperature is determined by the condition $H(T_{*1})\simeq\Gamma_{N_1}^0$. Equivalently, this condition can be expressed as 
\begin{align}
K_1< \frac{4B_1^2}{B_\text{ins}^{3/2}}\left(\frac{T_\phi}{M_\phi}\right)^2\,,\label{eq:N1dom-K1}
\end{align}
which establishes the condition for an $N_1$-dominated phase prior to its decay.

We now turn to the calculation of the baryon yield. Working in a comoving volume, we denote the initial number of inflatons by $N_\phi$. Each inflaton decay channel produces a comoving number of RHNs given by $N_i^{\mathrm{prod}}=2B_iN_\phi$. After all RHN species have decayed, the total comoving lepton asymmetry is given by 
\begin{align}
N_\text{B-L}=\sum_i N_i^\text{prod} \epsilon_i=2 N_\phi\sum_i B_i \epsilon_i = 2 N_\phi \epsilon_\text{eff}\,.\label{eq:NB-L}
\end{align}
Immediately after $N_{2,3}$ decay, the comoving entropy is
\begin{align}
S_\text{ins}=\frac{4}{3} \frac{B_\text{ins}M_\phi N_\phi}{T_\text{ins}}=\frac{4}{3} \frac{M_\phi N_\phi}{T_\phi}B_\text{ins}^{3/4}\,.
\end{align}
The entropy dilution factor associated with the subsequent decay of $N_1$ is defined as
\begin{align}
\Delta=\frac{S_\text{final}}{S_\text{ins}}\,.
\end{align}
Accounting for the entropy dilution induced by the delayed decay of $N_1$, the final baryon yield is given by
\begin{align}
Y_\text{B}=\frac{3}{2}c_\text{sph} \frac{T_\phi}{M_\phi} \frac{\epsilon_\text{eff}}{B_\text{ins}^{3/4} \Delta}\,.\label{eq:YB-delayedN1gen}
\end{align}
The remaining task is to determine the entropy increase induced by the delayed decay of $N_1$ for different cosmological evolution histories. Two possibilities arise: (a) $N_1$ dominates the energy density of the universe before decaying; and (b) $N_1$ decays before becoming dominant.\\

\noindent {\bf (a) $N_1$ domination before decay}\\

When nonrelativistic $N_1$ dominates the energy density of the universe well before decaying, the final comoving entropy is given by
\begin{align}
S_\text{final}=\frac{4}{3} \frac{M_1N_1^\text{prod}}{T_{*1}}=\frac{8}{3} \frac{B_1M_1N_\phi}{T_{*1}}\,.
\end{align}
The final baryon yield is then obtained by dividing the comoving asymmetry in Eq.~\eqref{eq:NB-L} by the final comoving entropy:
\begin{align}
Y_\text{B}^\text{dom}=\frac{3}{4}c_\text{sph} \sqrt{K_1} \frac{\epsilon_\text{eff}}{B_1} \,,\label{eq:YB-delayedN1-dom}
\end{align}
where $K_1$ is subject to the constraint given in Eq.~\eqref{eq:N1dom-K1}. 
The same result can alternatively be obtained by evaluating the entropy dilution factor $\Delta$ in Eq.~\eqref{eq:YB-delayedN1gen}
\begin{align}
\Delta=\frac{S_\text{final}}{S_\text{ins}}=\frac{2B_1}{B_\text{ins}^{3/4}} \frac{M_1}{M_\phi}\frac{T_\phi}{T_{*1}}\,.
\end{align}

\noindent {\bf (b) $N_1$ decay before domination}\\

Let $T_-$ and $T_+$ denote the radiation-bath temperatures immediately before and after the decay of $N_1$, respectively. We define the ratio of the $N_1$ energy density to the radiation energy density immediately before its decay as
\begin{align}
R_D=\left.\frac{\rho_{N_1}}{\rho_R}\right|_{T_-}\,.
\end{align}
Decay before dominating corresponds to $R_D<1$. Energy conservation implies
\begin{align}
\rho_R\big|_{T_+}=(1+R_D)\rho_R\big|_{T_-}\,.
\end{align}
Since $s\propto \rho_R^{3/4}$, neglecting cosmic expansion during the decay of $N_1$, the entropy increase is given by
\begin{align}
\Delta=(1+R_D)^{3/4}\,.
\end{align}
Inserting this result into Eq.~\eqref{eq:YB-delayedN1gen} yields
\begin{align}
Y_\text{B}^\text{decay}=\frac{3}{2}c_\text{sph} \frac{T_\phi}{M_\phi} \frac{\epsilon_\text{eff}}{[B_\text{ins}(1+R_D)]^{3/4} }\,.\label{eq:YB-delayedN1-decaygen}
\end{align}

For nonrelativistic $N_1$ decay, the energy density ratio $R_D$ can be determined by solving an equation involving $K_1$ and other model parameters. Once $N_1$ becomes nonrelativistic, its energy density ratio to radiation can be expressed in Eq.~\eqref{eq:rhoRatio} so that
\begin{align}
R_D=\frac{4M_1Y_{N_1}}{3T_-}\,.
\end{align}
Meanwhile, using the definition of $T_\text{dom}$ allows us to have $T_\text{dom}=4M_1Y_{N_1}/3$. So we can rewrite $R_D$ as
\begin{align}
R_D=\frac{T_\text{dom}}{T_-}\,.\label{eq:RDinT}
\end{align}
Applying energy conservation across the decay of $N_1$, we obtain
\begin{align}
\frac{T_-}{T_{*1}}=\frac{1}{(1+R_D)^{1/4}}\,,
\end{align}
where we have used $T_+=T_{*1}$.
Meanwhile, Eq.~\eqref{eq:N1dom-T*} gives
\begin{align}
\frac{T_\text{dom}}{T_{*1}}=\frac{2B_1}{B_\text{ins}^{3/4}}\frac{T_\phi}{M_\phi\sqrt{K_1}} \equiv D\,,\label{eq:Tdom-T*-ratio}
\end{align}
where $D>1$ corresponds to $N_1$ domination before its decay, whereas $D<1$ indicates that $N_1$ decays before becoming dominant. Substituting these results into Eq.~\eqref{eq:RDinT}, we obtain the following equation for $R_D$
\begin{align}
R_D=D (1+R_D)^{1/4}\,.\label{eq:RD-equality}
\end{align}
For a given value of $D$, this equation can be solved for $R_D$.

Using $T_\phi/M_\phi$ from Eq.~\eqref{eq:Tdom-T*-ratio} together with Eq.~\eqref{eq:RD-equality}, we can rewrite the baryon yield in Eq.~\eqref{eq:YB-delayedN1-decaygen} for the case in which $N_1$ decays nonrelativistically before dominating the energy density of the universe as follows:
\begin{align}
Y_\text{B}^\text{decay, NR}=\frac{3}{4}c_\text{sph} \sqrt{K_1}\frac{R_D}{1+R_D}\frac{\epsilon_\text{eff}}{B_1}\,.\label{eq:YB-delayedN1-decay-NR}
\end{align}
Here, $R_D/(1+R_D)$ represents the fraction of the total energy density carried by $N_1$ immediately before its decay. In the limit $R_D/(1+R_D)\to1$, Eq.~\eqref{eq:YB-delayedN1-decay-NR} reduces to Eq.~\eqref{eq:YB-delayedN1-dom}, recovering the baryon yield in the $N_1$-dominated scenario.

When the delayed-decaying $N_1$ remains relativistic, its energy density redshifts like radiation prior to its decay. Immediately before the decay of $N_1$, we have 
\begin{align}
R_D=\left.\frac{\rho_R}{\rho_{N_1}} \right|_{T_-}=\frac{B_1}{B_\text{ins}}\,,\label{eq:RDinR}
\end{align}
The entropy increase is given by
\begin{align}
\Delta=(1+R_D)^{3/4}=\left(1+\frac{B_1}{B_\text{ins}} \right)^{3/4}=B_\text{ins}^{-3/4}\,.
\end{align}
Inserting this expression into Eq.~\eqref{eq:YB-delayedN1gen} yields the corresponding baryon asymmetry:
\begin{align}
Y_\text{B}^\text{decay, R}=\frac{3}{2}c_\text{sph} \frac{T_\phi}{M_\phi}\epsilon_\text{eff}\,.\label{eq:YB-delayedN1-decay-R}
\end{align}
The factor $B_\text{ins}^{3/4}$ in Eq.~\eqref{eq:YB-delayedN1gen} is exactly canceled out by the entropy increase resulting from relativistic $N_1$ decay. Substituting $R_D$ from Eq.~\eqref{eq:RDinR} into the general baryon yield expression for decay before domination, Eq.~\eqref{eq:YB-delayedN1-decaygen}, reproduces the result in Eq.~\eqref{eq:YB-delayedN1-decay-R}.

\section{Instantaneous decay}\label{sec:InstanDecay}
In this section, we present a numerical analysis of the instantaneous-decay scenario, in which all RHN species decay promptly after production.

\subsection{Parameter space and constraints}\label{sec:constraints}

The full parameter space can be divided into three distinct sectors, which we investigate in turn:
$$ \mathcal{P}=\left\{\text{neutrino masses, couplings, mixing parameters}\right\}$$

The mass sector comprises both light and heavy neutrinos. Since the two independent light-neutrino mass-squared differences are constrained by neutrino oscillation experiments, only one continuous free parameter remains for a given mass ordering, conventionally chosen to be the lightest neutrino mass, $m_\text{min}$. 

The heavy-neutrino mass spectrum can be broadly classified into three categories:
\begin{itemize}
\item hierarchical: $M_i \ll M_j$.
\item mild hierarchical: $M_j/M_i \sim \mathcal{O}(1-10)$, with $M_j>M_i$. 
\item degenerate: $M_i\sim M_j$ with $|M_i-M_j| \ll M_{i,j}$. 
\end{itemize}
In this work, we assume a non-resonant heavy-neutrino mass spectrum,  including both hierarchical and mildly hierarchical spectra. The RHN mass spectrum is parameterized by the mass ratios defined in Eq.~\eqref{eq:HNmassSpectrum}.

The relevant couplings include the inflaton–RHN coupling, $y_\phi$, and the neutrino Dirac Yukawa coupling matrix, $Y_{\alpha i}$. Using the Casas–Ibarra parametrization in Eq.~\eqref{eq:Y-CI}, the latter can be expressed in terms of a complex orthogonal matrix $R$, with the remaining parameters treated separately. The matrix $R$ can be parameterized as
\begin{align}
R=\left(
\begin{array}{ccc}
c_{12}c_{13} & s_{12}c_{13} & s_{13}         \\
-s_{12}c_{23}-c_{12}s_{23}s_{13} & c_{12}c_{23}-s_{12}s_{23}s_{13} & s_{23}c_{13} \\
s_{12}s_{23}-c_{12}c_{23}s_{13} & -c_{12}s_{23}-s_{12}c_{23}s_{13} & c_{23}c_{13}\\
\end{array}
\right)\,,\label{eq:R-rotation}
\end{align}
where $c_{ij}=\cos \omega_{ij}, s_{ij}=\sin \omega_{ij}$ and $\omega_{ij}=x_{ij}+i y_{ij}$ with $x_{ij}, y_{ij}$ being real parameters. Thus, the general complex orthogonal matrix $R$ introduces six independent real parameters.

The Casas–Ibarra parametrization in Eq.~\eqref{eq:Y-CI} also involves the light-neutrino mixing matrix $U$. The unflavored CP asymmetries depend only on $Y^\dagger Y$, in which the dependence on $U$ cancels. In the flavored regime, however, individual flavor asymmetries depend on $U$, and flavor-dependent washout can affect their contributions to the final baryon asymmetry. In our non-thermal leptogenesis framework, washout effects are assumed to be negligible, so that the individual flavor asymmetries contribute to the total asymmetry without flavor-dependent suppression. Consequently, the final baryon yield remains independent of $U$, even when the heavy-neutrino masses lie in the range conventionally associated with flavored leptogenesis.

In summary, the full parameter space of the model is specified by
$$\mathcal{P}=\left\{ m_\text{min}, M_1, r_2, r_3, y_\phi, x_{ij},y_{ij}\right\},\quad  ij=12,13,23\,.$$
This corresponds to a total of 11 independent real parameters under the assumptions adopted in our framework.

Our investigation of the parameter space is subject to several constraints, as specified below.
First, we restrict our analysis to non-thermal leptogenesis, requiring that the non-thermalization and negligible-washout conditions discussed in Eqs.~\eqref{eq:ntcondition} and \eqref{eq:TlimitOfDL2} be satisfied. Specifically, we impose $T_{\mathrm{RH}}<M_i$ for each RHN species, or equivalently, $T_{\mathrm{RH}}<\min\{M_i\}$ in this scenario.

Further constraints arise from general physical considerations. Perturbativity requires $|y_\phi|<\sqrt{4\pi}$ for the inflaton coupling, while for the neutrino Yukawa couplings, we adopt the entry-wise perturbativity condition $\max_{\alpha,i}|Y_{\alpha i}|<\sqrt{4\pi}$. The production of all RHN species through perturbative inflaton decays requires the kinematic condition $\max\{M_i\}<M_\phi/2$, with the inflaton mass fixed at $M_\phi=10^{13}\,\mathrm{GeV}$ throughout our analysis. In addition, the CP asymmetry of each RHN species must satisfy the physical bound $|\epsilon_i|\leq1$.

Additionally, we require the baryon yield to have the correct sign by imposing $\epsilon_{\mathrm{eff}}=\sum_i B_i\epsilon_i>0$. To ensure that the non-resonant approximation remains valid, we impose the condition
\begin{align}
\frac{|M_i-M_j|}{\left(\Gamma_{N_i}^0+\Gamma_{N_j}^0\right)/2}\geq \mathcal{S}_\text{NR}\,.\label{eq:NonResonance}
\end{align}
where we adopt a moderately conservative threshold of $\mathcal{S}_\text{NR}=10$.

Since the individual CP asymmetries can have either sign, we introduce a cancellation factor for the branching-weighted effective CP asymmetry,
\begin{align}
\mathcal{C} \equiv 1-\frac{|\sum_i\epsilon_{i}B_i|}{\sum_i|\epsilon_i|B_i}\,.
\end{align}
By construction, $\mathcal{C}=0$ corresponds to the absence of cancellation, while $\mathcal{C}\to1$ indicates nearly complete cancellation among the contributions from different RHN species. Large values of $\mathcal{C}$ correspond to configurations approaching the hypersurface $\sum_i B_i\epsilon_i=0$ in the model parameter space, generally requiring correlations among the model parameters. To avoid strong cancellations, we impose the constraint $\mathcal{C}\leq0.3$.

In addition to the above constraints, the instantaneous-decay scenario requires the decay-rate hierarchy $\min\{\Gamma_{N_1},\Gamma_{N_2},\Gamma_{N_3}\}\gg\Gamma_\phi$, without imposing the condition $K_i\ll1$ on individual RHN species.

Finally, we require the predicted baryon yield to reproduce the observed value inferred from Planck data~\cite{Planck:2018vyg},
\begin{align}
Y_{\mathrm{B}}^{\mathrm{obs}}=\left(8.72\pm 0.08\right)\times10^{-11}\,.
\end{align}
Although the light-neutrino mixing parameters do not enter the CP asymmetries in our framework, the neutrino mass-squared differences measured in oscillation experiments~\cite{Esteban:2024eli},
\begin{align}
\Delta m_{21}^2&=\left(7.537^{+0.094}_{-0.10}\right)\times10^{-5}~\mathrm{eV}^2,\quad
\Delta m_{3l}^2=\begin{cases}
\left(+2.521^{+0.026}_{-0.018}\right)\times10^{-3}~\mathrm{eV}^2\quad(\text{NO})\\
\left(-2.500^{+0.024}_{-0.023}\right)\times10^{-3}~\mathrm{eV}^2\quad(\text{IO})
\end{cases}
\end{align}
constrain the parameter space through the light-neutrino mass spectrum.

\subsection{Analytical analysis on CP asymmetries}\label{sec:CP-analytic}

We first investigate the parameter dependence of the CP asymmetries analytically before turning to the numerical analysis. The CP asymmetry generated by the decay of $N_i$ is given by
\begin{align}
\epsilon_i &= \frac{1}{8\pi(Y^\dagger Y)_{ii}}\sum_{j\neq i} \text{Im}\left[(Y^\dagger Y)_{ij}^2\right] g\!\left(\frac{M_j^2}{M_i^2}\right) \label{eq:epsilon-Y}\\
&=\displaystyle\frac{M_1}{8\pi v^2}\frac{1}{\sum_k m_k |R_{ki}|^2} \sum_{j\neq i} \left[\text{Im} \left( \sum_k m_k R_{ki}^* R_{kj}\right)^2 r_j~g\left(\frac{r_j^2}{r_i^2}\right) \right]\,,\label{eq:epsilon-CI}
\end{align}
where the final equality follows from the Casas–Ibarra parametrization in Eq.~\eqref{eq:Y-CI} and the loop function is given by
\begin{align}
g(x) = \sqrt{x}\left[\frac{2-x}{1-x} - \left(1+x\right)\ln\left(1+\frac{1}{x}\right)\right] \,. \label{eq:g(x)}
\end{align}
The individual unflavored CP asymmetries are independent of the lepton mixing matrix, as the PMNS matrix cancels out in $Y^\dagger Y$. Consequently, a nonzero unflavored CP asymmetry requires a complex Casas–Ibarra matrix $R$.

The lightest neutrino mass enters the CP asymmetry through both the numerator and denominator of Eq.~\eqref{eq:epsilon-CI} in a relatively involved way. In the hierarchical light-neutrino mass regime, defined by
\begin{align}
m_\text{min}\ll \sqrt{\Delta m_\text{atm}^2},\sqrt{\Delta m_\text{sol}^2}\,,
\end{align}
where $\Delta m_\text{atm}^2$ and $\Delta m_\text{sol}^2$ denote the mass-squared differences measured by atmospheric and solar neutrino experiments, respectively, the lightest neutrino mass can be safely approximated as zero. In practice, this hierarchical regime requires $m_\text{min}\lesssim 10^{-5}$ eV, making the precise value of $m_\text{min}$ essentially irrelevant to the CP asymmetries. For a non-hierarchical light-neutrino spectrum, the dependence on $m_\text{min}$ is not negligible in principle; however, given the relative magnitudes of the terms entering $\epsilon_i$, its impact is expected to remain relatively small.

The dependence of the CP asymmetries on the overall RHN mass scale is explicit. For fixed Casas–Ibarra matrix $R$, light-neutrino masses, and heavy-neutrino mass ratios $r_i$, each CP asymmetry scales linearly with the lightest RHN mass, $\epsilon_i\propto M_1$.

The heavy-neutrino mass spectrum affects the CP asymmetries in two ways. First, it enters the Yukawa combinations $\left(Y^\dagger Y\right)_{ij}$, thereby affecting the magnitude of the CP-violating interference terms. Second, the mass ratios enter the loop function $g\left(r_j^2/r_i^2\right)$, which determines the relative weight of the contribution from the virtual RHN $N_j$ to the CP asymmetry generated by the decaying state $N_i$. Consequently, varying the heavy-neutrino mass spectrum modifies both the magnitude of the Yukawa-induced CP-violating terms and the relative importance of the different loop contributions.

The last, and perhaps most important, set of parameters are those of the $R$ matrix, namely ${x_{ij},y_{ij}}$, which enter through the complex rotation angles $\omega_{ij}=x_{ij}+iy_{ij}$. The elements of $R$ contain complex sines and cosines, whose squared magnitudes take the form
\begin{align}
|\cos(x_{ij}+iy_{ij})|^2
&=\cos^2x_{ij}+\sinh^2y_{ij}
\xrightarrow[]{\text{large}~y_{ij}}
\frac{1}{4}e^{2|y_{ij}|}\,,
\label{eq:cosw}\\
|\sin(x_{ij}+iy_{ij})|^2
&=\sin^2x_{ij}+\sinh^2y_{ij}
\xrightarrow[]{\text{large}~y_{ij}}
\frac{1}{4}e^{2|y_{ij}|}\,.
\label{eq:sinw}
\end{align}
For large $|y_{ij}|$, the combinations entering $Y^\dagger Y$ can grow exponentially as $e^{2|y_{ij}|}$. The imaginary parts $y_{ij}$ therefore primarily control the overall magnitude of the Yukawa couplings and, consequently, the magnitude of the CP asymmetries, while rapidly approaching the perturbativity bound as $|y_{ij}|$ increases. In contrast, the real parts $x_{ij}$ enter through the oscillatory factors $\sin x_{ij}$ and $\cos x_{ij}$ and therefore primarily control the relative signs and magnitudes of the different contributions. Through these relative phases and weights, variations in $x_{ij}$ can significantly modify the interference and cancellation among different contributions to the CP asymmetries, giving rise to the detailed structure of their dependence on the $R$-matrix parameters.

\subsection{Numerical analysis on CP asymmetries}\label{sec:CP-numeric}
The analysis in this section illustrates the dependence of the CP asymmetries on the model parameters and provides quantitative estimates of the magnitude of these effects.

In this scenario, the reheating temperature is determined by the condition $H(T_{\mathrm{RH}})=\Gamma_\phi$, allowing us to trade the inflaton–RHN coupling $y_\phi$ for $T_{\mathrm{RH}}$ as a model parameter. The resulting baryon yield can be evaluated using Eq.~\eqref{eq:YBdecay3}. By requiring agreement with the observed baryon asymmetry, we determine the reheating temperature $T_{\mathrm{RH}}$ for each parameter point, subject to the constraints specified in the previous section.

We sample the remaining free parameters, 
$$\mathcal{P}=\left\{ m_\text{min}, M_1, r_2, r_3, x_{ij},y_{ij}\right\}$$
over the following domains
\begin{align}
m_\text{min} \in [10^{-5},10^{-2}]~\text{eV},\quad M_1\in [10^7, 5\times 10^{12}]~\text{GeV},\quad
r_2,r_3 \in [1.1,100], \quad x_{ij}\in[0,2\pi].\label{eq:paramRange}
\end{align}
The parameters $y_{ij}$ are constrained according to Eqs.~\eqref{eq:y13bound}, \eqref{eq:y23bound}, and \eqref{eq:y12bound}.
Out of an initial sample of $5\times 10^5$ Monte Carlo points, $3545$ pass all theoretical and observational viability criteria. A representative benchmark point is provided in Table~\ref{tab:BP}; this point simultaneously accommodates the observed $Y_\text{B}$ and the active neutrino mass-squared differences. In the ensuing discussion, we demonstrate the sensitivity of the model by varying one or two parameters across the intervals defined in Eq.~\eqref{eq:paramRange}, while anchoring all unvaried parameters to this benchmark. For comparison, we present results both before and after imposing all constraints where applicable.

\begin{table}
	\centering
	\caption{Benchmark point consistent with baryon asymmetry and oscillation }\label{tab:BP}
	\begin{tabular}{c c c c|ccc|ccc|c}
		\toprule\midrule
	$m_\text{min}$~[eV]&$M_1^{}$~[GeV]& $r_2$ & $r_3$& $x_{23}$ &$x_{13}$ & $x_{12}$ & $y_{23}$ &$y_{13}$ &$y_{12}$  & $T_\text{RH}$~[GeV] \\
		\hline
	$0.0029$ &$6.20\times 10^7$ & $87.61$ & $52.00$ & $4.36$ &$2.22$ &$0.61$& $-0.77$ &$-5.68$ & $0.95$& $2.64\times 10^5$ \\
		\bottomrule
	\end{tabular}
\end{table}

\begin{figure}[t!]
\centering
\includegraphics[width=0.5\textwidth]{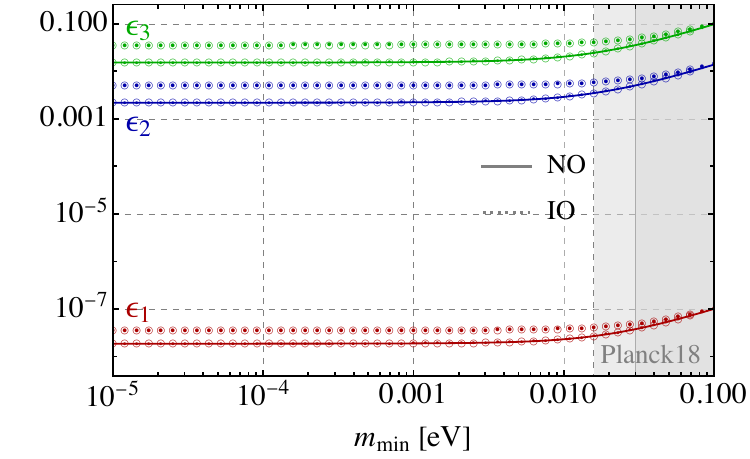}
\caption{Dependence of the CP asymmetries $\epsilon_i$ on the lightest neutrino mass $m_{\mathrm{min}}$ for both light-neutrino mass orderings. The curves are obtained by varying $m_{\mathrm{min}}$ while keeping the other benchmark parameters fixed. Different colors distinguish the CP asymmetries $\epsilon_i$, while solid and dotted lines represent NO and IO, respectively. Points satisfying all imposed constraints are marked with circles. The gray-shaded region indicates the region excluded by the cosmological constraint from Planck~\cite{Planck:2018vyg}.}
\label{fig:epsmmin}
\end{figure}

The dependence of the CP asymmetries $\epsilon_i$ on $m_\text{min}$ for both light-neutrino mass orderings is shown in Fig.~\ref{fig:epsmmin}. 
With the remaining parameters fixed at their benchmark values, all three CP asymmetries are nearly independent of $m_{\min}$ for $m_{\min}\lesssim10^{-3}\,\mathrm{eV}$ and begin to rise gradually around $10^{-2}\,\mathrm{eV}$. The IO curves lie above their NO counterparts, with the separation narrowing as the light-neutrino masses approach degeneracy. Both orderings exhibit $\lvert\epsilon_3\rvert\simeq7\lvert\epsilon_2\rvert\gg\lvert\epsilon_1\rvert$ throughout the range shown.

The similar shapes of the $\epsilon_2$ and $\epsilon_3$ curves follow from the benchmark value $y_{13}=-5.68$. At this value, $e^{i\omega_{13}}$ dominates both $\sin\omega_{13}$ and $\cos\omega_{13}$, giving $\sin\omega_{13}\simeq-i\cos\omega_{13}$. For $R$ matrix parameterized in Eq.~\eqref{eq:R-rotation}, the second and third rows of $R$ are then approximately $i\sin\omega_{23}$ and $i\cos\omega_{23}$ times the first row, respectively. It follows that
\begin{align}
(Y^\dagger Y)_{ij}=\frac{M_1\sqrt{r_ir_j}}{v^2}\sum_k m_k R_{ki}^*R_{kj}
\simeq
\frac{M_1\sqrt{r_ir_j}}{v^2} R_{1i}^*R_{1j}
\left(m_1+|\sin\omega_{23}|^2m_2+|\cos\omega_{23}|^2m_3\right)\,.\label{eq:YdagYinBP}
\end{align}
For $\omega_{23}=4.36-0.77i$, the mass combination in parentheses is $m_1+1.60\,m_2+0.84\,m_3$. It enters the one-loop numerator quadratically and the decay width linearly, so $\epsilon_2$ and $\epsilon_3$ each scale approximately with one power of this combination. As $m_{\min}\to0$, the two heavier light-neutrino masses approach values fixed by the oscillation splittings. The weighted mass consequently approaches $0.056\,\mathrm{eV}$ in NO and $0.130\,\mathrm{eV}$ in IO, accounting for the factor of about $2.3$ between the corresponding plateaus. In the quasi-degenerate limit, it approaches $3.44\,m_{\min}$ for either ordering, explaining both the rise and the convergence of the curves.

The hierarchy among the three asymmetries reflects their different loop contributions. At $r_2/r_3\simeq1.68$, the loop weights and decay widths give the nearly constant ratio $(\lvert\epsilon_3/\epsilon_2\rvert\simeq7)$. The pronounced suppression of $\epsilon_1$ arises from the nearly equal and opposite $N_2$- and $N_3$-loop contributions to $N_1$ decay, while $\epsilon_2$ and $\epsilon_3$ are each dominated by a single loop contribution.
The shaded boundaries correspond to the Planck 2018 + BAO limit $\sum_i m_i<0.12\,\mathrm{eV}$, which gives $m_{\min}\lesssim0.030\,\mathrm{eV}$ in NO and $m_{\min}\lesssim0.016\,\mathrm{eV}$ in IO. Within these respective intervals, $\epsilon_3$ increases by a factor of about $2.3$ in NO and by about $15\%$ in IO relative to its plateau. 

\begin{figure}[t!]
\centering
\includegraphics[width=\textwidth]{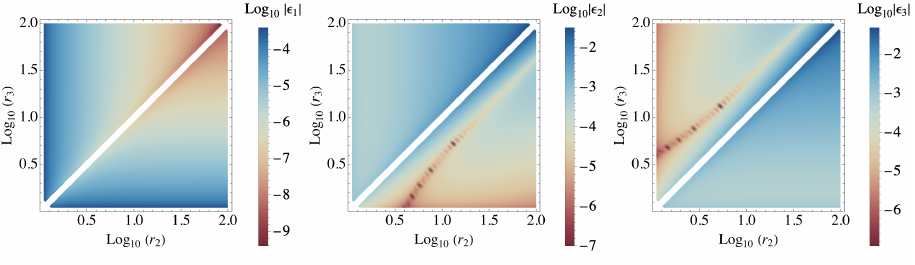}
\caption{CP asymmetries as a function of $r_2$ and $r_3$. The diagonal white band indicates the imposed degeneracy cut.}
\label{fig:epsr2r3}
\end{figure}

For the CP asymmetries as functions of $r_2$ and $r_3$, with all other parameters fixed at their benchmark values, the dependence can be understood in terms of the two contributions of the form $r_j g(r_j^2/r_i^2)$, with their relative weights fixed by the remaining parameters according to Table~\ref{tab:BP}. We plot $\log_{10}|\epsilon_i|$ as functions of $r_2$ and $r_3$ in Fig.~\ref{fig:epsr2r3}.
The $\epsilon_1$ panel is notably smoother than the other two. Since $\epsilon_1$ receives contributions proportional to $r_2g(r_2^2)$ and $r_3g(r_3^2)$, with both $r_2,r_3>1$, there is no dependence on the ratio $r_3/r_2$. In the upper-right region, where both $r_2$ and $r_3$ are large, the loop function is suppressed according to $g(x)\simeq -3/(2\sqrt{x})$ for $x\gg1$, resulting in a gradual decrease of $|\epsilon_1|$.
The $\epsilon_2$ panel exhibits a distinctly non-symmetric structure about the $r_2=r_3$ diagonal. The two contributions to $\epsilon_2$ are proportional to $g(1/r_2^2)$ and $r_3g(r_3^2/r_2^2)$. While $1/r_2^2<1$ throughout the plotted region, the argument $r_3^2/r_2^2$ of the second loop function crosses unity along $r_2=r_3$, where $g(x)$ is singular. Consequently, the second contribution changes sign when crossing this diagonal, leading to the different behavior in the two regions. A band of relatively small $|\epsilon_2|$ can also be seen approximately parallel to the $r_2=r_3$ diagonal. This feature arises from a near cancellation between the two contributions, which can be schematically written as
\begin{align}
A_1 g\left(\frac{1}{r_2^2}\right)+A_2r_3g\left(\frac{r_3^2}{r_2^2}\right)\simeq0\,,
\end{align}
where $A_1$ and $A_2$ are numerical coefficients fixed by the other benchmark parameters. Since the cancellation condition primarily determines a particular value of the ratio $r_3/r_2$, the resulting band approximately follows a line parallel to $r_2=r_3$.
The behavior away from the diagonal can be further understood from the limiting forms of the second contribution. For $r_2\gg r_3$, one finds
\begin{align}
r_3g\left(\frac{r_3^2}{r_2^2}\right)\sim
\left[2-\ln\left(\frac{r_2}{r_3}\right)\right]\frac{r_3^2}{r_2}\,,
\end{align}
whereas for $r_2\ll r_3$,
\begin{align}
r_3g\left(\frac{r_3^2}{r_2^2}\right)\sim-\frac{3}{2}r_2\,.
\end{align}
Thus, in the lower-right region, where $r_2\gg r_3$, the second contribution is strongly suppressed by $r_3^2/r_2$, explaining the much smaller $|\epsilon_2|$ there compared with the corresponding upper-right region.
The $\epsilon_3$ panel is obtained from the $\epsilon_2$ panel by the interchange $r_2\leftrightarrow r_3$ and therefore exhibits the corresponding mirror structure. We do not repeat the analysis here.

\begin{figure}[t!]
\centering
\includegraphics[width=\textwidth]{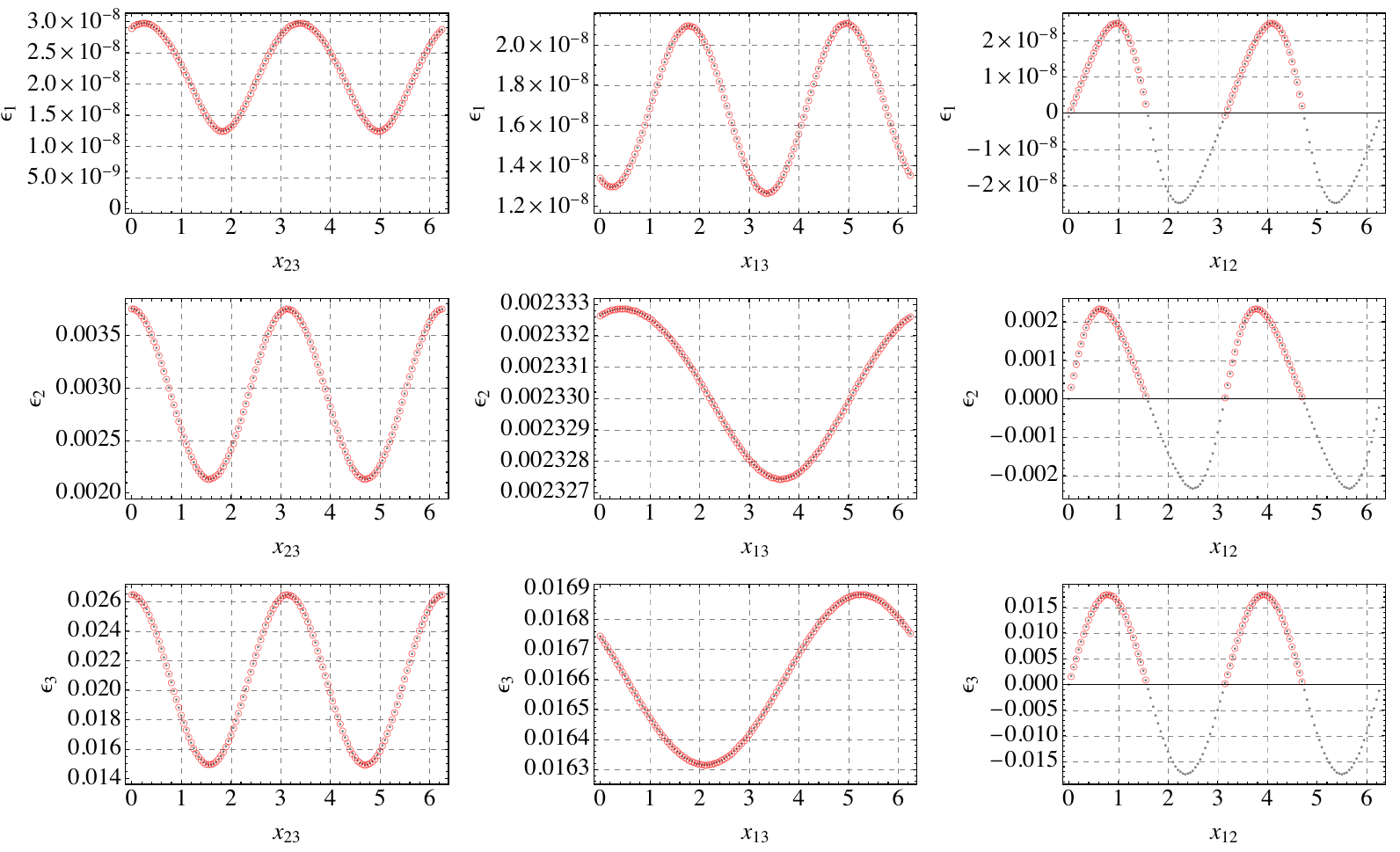}
\caption{Variation of CP asymmetries as a function of a single $x_{ij}$, with all other parameters fixed to their benchmark values. Black points show parameter sets before imposing all constraints, whereas red circled points satisfy all constraints.}
\label{fig:epsxij}
\end{figure}

\begin{figure}[t!]
\centering
\includegraphics[width=\textwidth]{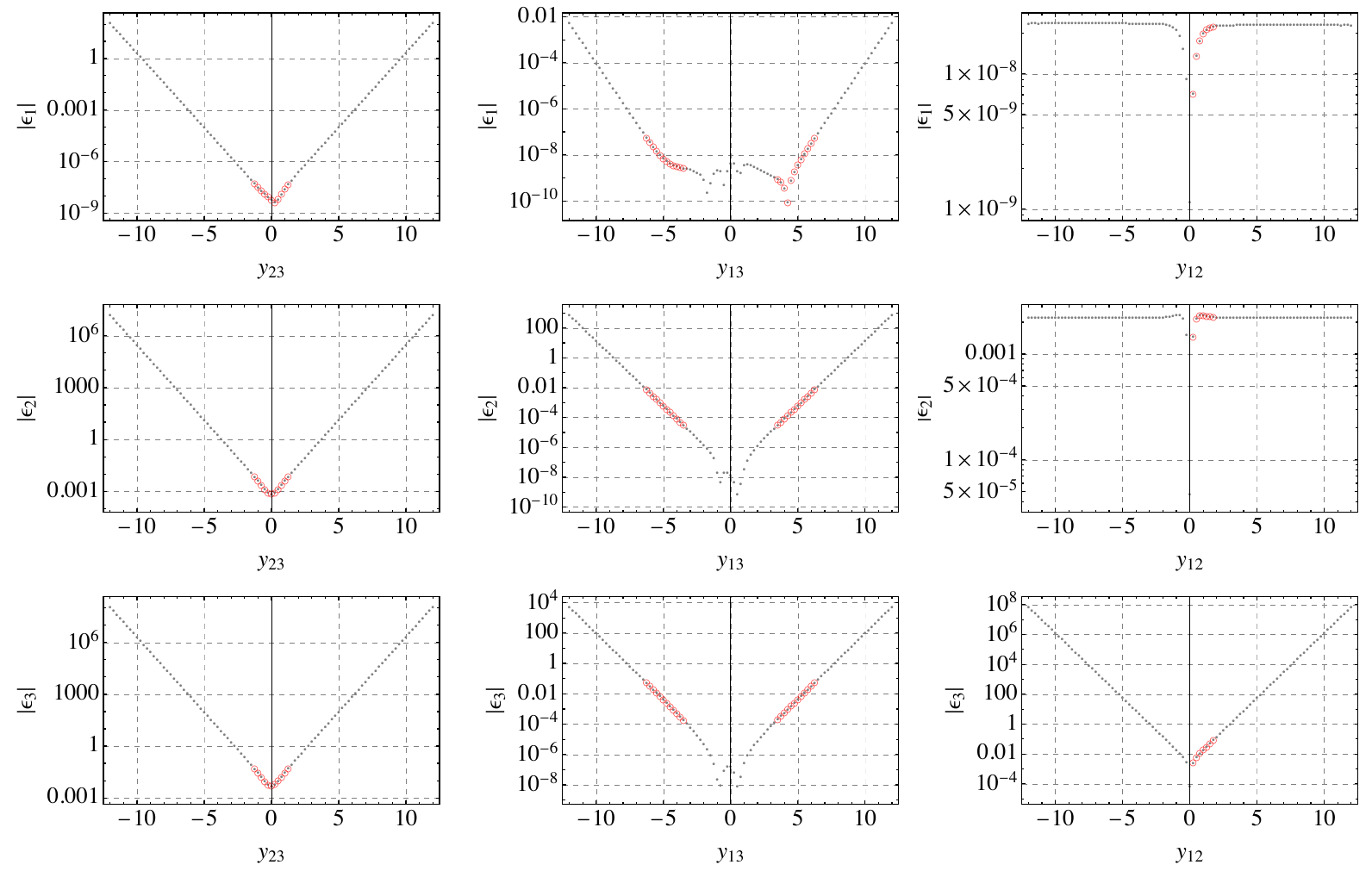}
\caption{Variation of the CP asymmetries as a function of a single $y_{ij}$. Black points show the results before imposing all constraints, while red circles indicate points satisfying all constraints.
}
\label{fig:epsyij}
\end{figure}

The dependence of the CP asymmetries on the parameters of the $R$ matrix is shown in Figs.~\ref{fig:epsxij} and \ref{fig:epsyij}. As expected, the CP asymmetries exhibit oscillatory dependence on $x_{ij}$ and exponential growth for large absolute values of $y_{ij}$. The imposed constraints affect the three $x_{ij}$ parameters in a non-uniform manner. For $x_{23}$ and $x_{13}$, the accepted points closely follow the unconstrained curves, indicating that these parameters are only weakly restricted. In contrast, the allowed values of $x_{12}$ are confined to distinct periodic intervals. This pattern is observed for all three $\epsilon_i$, whose relative ordering remains unchanged throughout the scan.
To elucidate the stronger sensitivity of the accepted points to $x_{12}$, we use Eq.~\eqref{eq:YdagYinBP} at fixed neutrino mass parameters
\begin{align}
(Y^\dagger Y)_{ij}&\propto R_{1i}^*R_{1j}
\left(m_1+|\sin\omega_{23}|^2m_2+|\cos\omega_{23}|^2m_3\right)\,,
\end{align}
the parameter $x_{23}$ enters through the positive mass combination in the last term. Expressing the $R$-matrix elements in the first factor in terms of the complex rotation angles, we obtain
\begin{align}
\{(Y^\dagger Y)_{23},(Y^\dagger Y)_{13},(Y^\dagger Y)_{12}\} &\propto \left\{ R_{12}^*R_{13}, R_{11}^*R_{13}, R_{11}^*R_{12} \right\}=-|c_{13}|^2\{ i s_{12}^*, ic_{12}^*, -c_{12}^*s_{12}  \}\,,
\end{align}
where $c_{ij}=\cos \omega_{ij}, s_{ij}=\sin \omega_{ij}$. Since
\begin{align}
\text{Im} \left[ (i s_{12}^*)^2\right] = \text{Im} \left[ (i c_{12}^*)^2\right] = \text{Im} \left[ (-c_{12}^*s_{12})^2\right]=\frac{1}{2}\sin (2x_{12})\sinh (2y_{12}) \,,\label{eq:commonAnularFactor}
\end{align}
all six loop contributions share the same leading angular factor. As $x_{12}$ varies, this common factor changes sign upon crossing zero, causing the CP asymmetries to change sign correspondingly. The distinct allowed intervals highlighted by circles therefore arise from the imposed sign constraint on the branching-weighted sum $\sum_i B_i\epsilon_i$.
When varying $y_{ij}$, we observe the expected exponential growth of all three CP asymmetries with increasing $|y_{ij}|$. This rapid growth can lead to violations of both the perturbativity bound and the physical bound on the CP asymmetries, $|\epsilon_i|\leq1$, indicating the breakdown of the perturbative one-loop approximation in the corresponding parameter regions. Furthermore, the requirement of a positive baryon yield selects a particular branch of $y_{12}$, consistent with the sign dependence of the common angular factor in Eq.~\eqref{eq:commonAnularFactor}.

\subsection{Model-independent constraint on $T_\text{RH}$}\label{sec:TRH}
The reheating temperature remains poorly constrained, apart from the lower bound imposed by successful BBN. A direct inflaton--RHN coupling links reheating dynamics to neutrino physics, allowing neutrino observables and the baryon asymmetry generated through leptogenesis to constrain the reheating temperature.
In this section, we aim to derive a model-independent constraint on $T_{\mathrm{RH}}$. Here, by ``model-independent,'' we mean that our analysis does not rely on a specific inflationary model or assumptions about the detailed flavor structure of the neutrino sector.

To estimate the lower and upper reheating-temperature envelopes, $T_{\mathrm{RH}}^{\min,\max}(M_1)$, we perform constrained multistart optimization over the six real parameters ${x_{12},y_{12},x_{13},y_{13},x_{23},y_{23}}$ on a grid of $M_1$ values, for fixed $m_{\mathrm{min}}=10^{-5}~\mathrm{eV}$ for normal ordering of light neutrino masses and five representative choices of ${r_2,r_3}$. The analyses in Secs.~\ref{sec:CP-analytic} and \ref{sec:CP-numeric} show that, within the cosmologically allowed parameter region, the CP asymmetries exhibit only minor differences between NO and IO and depend weakly on $m_{\min}$ for $m_{\min}\leq10^{-3}\,\mathrm{eV}$. Moreover, the CP asymmetries are relatively insensitive to variations in $m_{\min}$ compared with those in other model parameters. We therefore adopt a fixed benchmark value of $m_{\min}$ in our numerical analysis.
These benchmark mass ratios are selected from the ranges specified in Eq.~\eqref{eq:paramRange}, covering spectra with $\mathcal{O}(10\%)$ mass splittings among all three RHNs or between either the two lighter or the two heavier RHNs, as well as spectra with $\mathcal{O}(1)$ mass splittings and hierarchical spectra. The light-neutrino mass spectrum is determined by $m_{\mathrm{min}}$ and the mass-squared differences measured in neutrino oscillation experiments.
For each candidate, the observed baryon asymmetry determines $T_{\mathrm{RH}}=Y_B^{\mathrm{obs}}M_\phi/[(3/2)c_{\mathrm{sph}}\epsilon_\text{eff}]$ for kinematically open channels. 
Independent random pools and structured non-resonant and upper-temperature seeds, supplemented by solutions from the preceding mass point, provide diverse starting configurations. Interior-point optimization is followed, when required, by restarts, high-precision Karush–Kuhn–Tucker (KKT) refinement and feasible-direction searches accounting for all active constraints. Accepted improvements satisfy all the constraints specified in Sec.~\ref{sec:constraints}, including Yukawa perturbativity, inflaton-decay kinematics, the reheating-temperature interval, RHN decay-width conditions, pairwise non-resonance, individual $|\epsilon_i|\leq1$, and the branching-weighted cancellation cut. 
Compiled machine-precision calculations accelerate the search, while independent 60-digit reevaluation checks physical feasibility; local convergence is assessed using normalized KKT residuals with tolerance $10^{-4}$, derivative stability, complementarity and finite feasible perturbations.
This provides a systematic exploration of the parameter space subject to constraints from the observed baryon asymmetry and neutrino oscillation data.

\begin{figure}[t!]
\centering
\includegraphics[width=\textwidth]{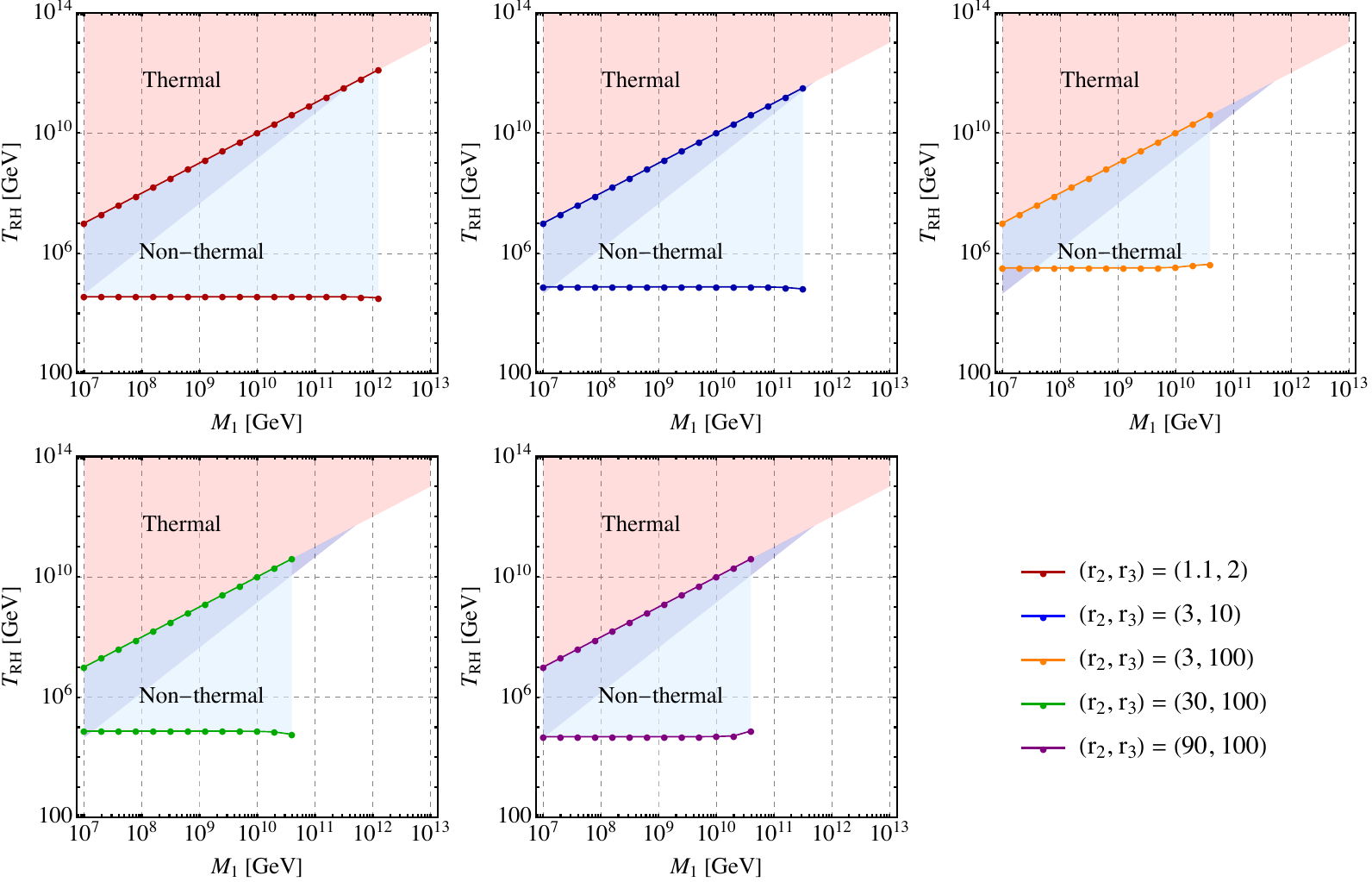}
\caption{Reheating-temperature envelopes in the instantaneous-decay scenario for five representative choices of ${r_2,r_3}$, distinguished by color. The points represent the lower and upper bounds, $T_{\mathrm{RH}}^{\min,\max}$, evaluated on a grid of $M_1$ values, with $m_{\mathrm{min}}=10^{-5}~\mathrm{eV}$. The endpoints of each curve are determined by the kinematic constraints. The light-blue region denotes the viable parameter space for non-thermal leptogenesis,
consistent with the observed baryon yield and the neutrino mass-squared differences measured in
oscillation experiments. The background shading follows the same convention as in Fig.~\ref{fig:4limits}.
 }
\label{fig:TrhvmN}
\end{figure}

\begin{figure}[t!]
\centering
\includegraphics[width=\textwidth]{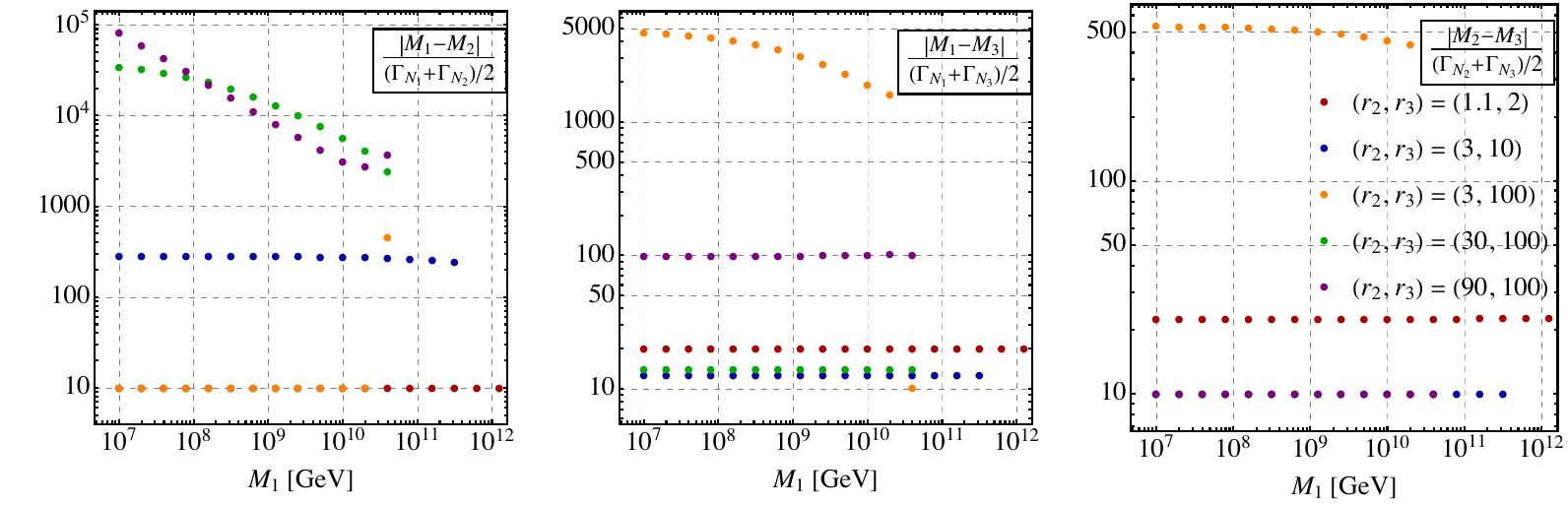}
\caption{Ratios of the heavy-neutrino mass splittings to the corresponding average decay widths for the three RHN pairs, evaluated at the parameter points yielding $T_{\mathrm{RH}}^{\min}$.}
\label{fig:nonResonance}
\end{figure}

The results are presented in Fig.~\ref{fig:TrhvmN}, showing that $T_{\mathrm{RH}}^{\max}$ closely follows the boundary $T_{\mathrm{RH}}=M_1$. From the baryon yield expression in Eq.~\eqref{eq:YBdecay3}, maximizing $T_{\mathrm{RH}}$ corresponds to minimizing $\epsilon_{\mathrm{eff}}$ while maintaining $Y_{\mathrm B}=Y_{\mathrm B}^{\mathrm{obs}}$. The non-thermalization requirement $T_{\mathrm{RH}}<M_1$ therefore imposes a lower bound,
\begin{align}
\epsilon_{\mathrm{eff}}>
\frac{Y_{\mathrm B}^{\mathrm{obs}}M_\phi}
{(3/2)c_{\mathrm{sph}}M_1}\,.
\end{align}
For fixed mass parameters, the angular parameters of the $R$ matrix provide sufficient freedom to tune $\epsilon_{\mathrm{eff}}$ toward this lower bound, as individual CP asymmetries can vary continuously and even change sign. Consequently, $T_{\mathrm{RH}}^{\max}$ can approach the non-thermalization boundary $T_{\mathrm{RH}}=M_1$.

Similarly, minimizing $T_{\mathrm{RH}}$ corresponds to maximizing $\epsilon_{\mathrm{eff}}$. The Davidson–Ibarra bound in Eq.~\eqref{eq:DIbound} is derived from the orthogonality of the $R$ matrix without imposing perturbativity constraints and can only be approached in the large $|y_{ij}|$ limit. As discussed previously, the CP asymmetries grow exponentially with increasing $|y_{ij}|$, potentially leading to violations of perturbativity. Our numerical results show that the non-resonance requirement in Eq.~\eqref{eq:NonResonance} determines the lower envelope of the reheating temperature. As illustrated in Fig.~\ref{fig:nonResonance}, all five benchmark configurations saturate the non-resonance constraint for one RHN pair, with the threshold set to $\mathcal{S}_{\mathrm{NR}}=10$.
To understand why the non-resonance constraint can be more restrictive than the perturbativity bound in limiting $\epsilon_{\mathrm{eff}}$, we introduce the shorthand notation $H=Y^\dagger Y$ for the Hermitian matrix and define the Yukawa column norms as follows:
\begin{align}
h_i=H_{ii}=\left(Y^\dagger Y \right)_{ii}=\sum_\alpha |Y_{\alpha i}|^2\,.
\end{align}
The corresponding rest-frame decay width can then be expressed as $\Gamma_{N_i}^0=M_i h_i/(8\pi)$. Accordingly, the non-resonance condition in Eq.~\eqref{eq:NonResonance} becomes
\begin{align}
r_i h_i +r_j h_j <\frac{16\pi}{\mathcal{S}_\text{NR}} \left|r_i-r_j\right|\,. \label{eq:nonResonance-h}
\end{align}
For fixed mass ratios ${r_2,r_3}$, the non-resonance condition restricts the Yukawa column norms to a bounded region. Increasing the Yukawa couplings enhances the RHN decay widths and may violate the non-resonance constraint, even for moderately separated heavy-neutrino masses. Using the non-negativity of the squared column norms, we obtain
\begin{align}
|Y_{\alpha i}|^2 \leq h_i < \frac{16\pi}{\mathcal{S}_\text{NR}} \frac{|r_i-r_j|}{r_i} \,.\label{eq:nonResonance-hs}
\end{align}
When $|r_i-r_j|/r_i\leq \mathcal{S}_\text{NR}/4$, the non-resonance constraint automatically enforces the entry-wise perturbativity bound. 
Using the above definitions, the CP asymmetry associated with $N_i$ decay in Eq.~\eqref{eq:epsilon-Y} can be expressed as
\begin{align}
    \epsilon_i&=\frac{1}{8\pi h_i} \sum_{j\neq i} \mathrm{Im} \left(H_{ij}^2\right) g\left(\frac{r_j^2}{r_i^2} \right)
    \leq \frac{1}{8\pi h_i} \sum_{j\neq i} |H_{ij}|^2  g\left(\frac{r_j^2}{r_i^2} \right) 
    \leq \frac{1}{8\pi } \sum_{j\neq i} h_j g\left(\frac{r_j^2}{r_i^2} \right) \nonumber\\
    &< \frac{2}{\mathcal{S}_\text{NR} } \sum_{j\neq i} \frac{|r_i-r_j|}{r_j} g\left(\frac{r_j^2}{r_i^2} \right) \,,
\end{align}
where we have applied the Cauchy–Schwarz inequality and used Eq.~\eqref{eq:nonResonance-hs}. For a fixed non-resonance threshold $\mathcal{S}_{\mathrm{NR}}$, we obtain an upper bound on each individual CP asymmetry that depends only on the heavy-neutrino mass ratios ${r_2,r_3}$. This explains the main features of the lower reheating-temperature envelope: its weak dependence on $M_1$ and its much stronger sensitivity to the mass ratios ${r_2,r_3}$.

A useful analytical limit is characterized by two enhanced Yukawa columns whose leading contributions to the seesaw relation approximately cancel, implying $h_j/r_j\simeq h_k/r_k$, while the remaining, relatively smaller column generates the dominant CP asymmetry. Such configurations provide candidates for realizing the lower reheating-temperature envelope controlled by the non-resonance constraint. Comparing the attainable values of $B_i|\epsilon_i|$ in these configurations helps explain the separation between the lower envelopes for different heavy-neutrino mass spectra.
Imposing all three pairwise constraints on the decay widths in Eq.~\eqref{eq:nonResonance-h}, we obtain
\begin{align}
|\epsilon_i|_{\rm est}\simeq{}&
\frac{2}{\mathcal{S}_\text{NR}}
\min\left\{
\frac{|r_i-r_j|}{r_j^2},\,
\frac{|r_i-r_k|}{r_k^2},\,
\frac{|r_j-r_k|}{r_j^2+r_k^2}
\right\}
\left|
r_jg\!\left(\frac{r_j^2}{r_i^2}\right)
-r_kg\!\left(\frac{r_k^2}{r_i^2}\right)
\right|\,.
\end{align}
Comparing these configurations in the limit $M_i\ll M_\phi$, where $B_i\simeq1/3$, we obtain the plateau estimates presented in Table~\ref{tab:epsEst} by approximating $\epsilon_{\mathrm{eff}}\simeq\epsilon_i/3$ for the dominant contribution.
\begin{table}
	\centering
	\caption{Estimates of the attainable CP asymmetries $|\epsilon_i|$ and the minimum reheating temperature $T_{\mathrm{RH}}^{\min}$ in the limit $M_i\ll M_\phi$. }\label{tab:epsEst}
	\begin{tabular}{c| c c c c}
		\toprule\midrule
	$(r_2,r_3)$ & $|\epsilon_1|_{\rm est}$ & $|\epsilon_2|_{\rm est}$ & $|\epsilon_3|_{\rm est}$ & $T_{\rm RH}^{\min}$ estimate [GeV]\\
		\hline
	$(1.1,2)$ & $0.0722$ & $0.138$ & $0.00146$ & $3.56\times10^4$\\
    $(3,10)$ & $0.00127$ & $0.0645$ & $0.0117$ &  $7.63\times10^4$\\
    $(3,100)$ & $0.000208$ & $0.00845$ & $0.0152$ & $3.24\times10^5$\\
    $(30,100)$ & $1.08\times10^{-6}$ & $0.0663$ & $0.0354$ & $7.42\times10^4$\\
    $(90,100)$ & $2.16\times10^{-9}$ & $0.102$ & $0.0962$ & $4.83\times10^4$\\
		\bottomrule
	\end{tabular}
\end{table}
For $(r_2,r_3)=(1.1,2)$, the small mass splitting between $N_1$ and $N_2$ enhances $\epsilon_2$, with the $N_1$- and $N_3$-loop contributions adding constructively in the preferred configuration. This yields the largest estimated CP asymmetry among the five benchmark spectra. The spectra $(3,10)$ and $(30,100)$ also favor $\epsilon_2$ as the dominant contribution. Their common mass ratio $r_3/r_2=10/3$ leads to nearly identical leading $N_3$-loop contributions, explaining the proximity of their lower reheating-temperature envelopes.
%
For $(r_2,r_3)=(3,100)$, the stronger mass hierarchy alters the relative importance of the loop contributions: the lighter-RHN loop contribution to $\epsilon_3$ is more effective than the heavier-RHN loop contribution to $\epsilon_2$, as reflected in the loop functions,
\begin{align}
\left|g\left(\frac{3^2}{100^2}\right)\right|\simeq0.151,\quad
\left|g\left(\frac{100^2}{3^2}\right)\right|\simeq0.045\,.
\end{align}
The dominant contribution therefore shifts to $\epsilon_3$, although the estimated attainable asymmetry remains smaller than those of the other benchmark spectra. For $(r_2,r_3)=(90,100)$, both $\epsilon_2$ and $\epsilon_3$ are enhanced by the small mass splitting between the two heavier RHNs, with the dominant-source approximation slightly favoring $\epsilon_2$. 

The branching fractions become increasingly important toward the upper end of each $M_1$ grid. Since $B_1\geq B_2\geq B_3$, phase-space suppression increasingly favors the production of lighter RHNs.
For $(r_2,r_3)=(90,100)$, the suppression of both heavier RHN production channels reduces the weighted contribution $B_2\epsilon_2$, tending to raise the lower reheating-temperature envelope. For $(30,100)$, the suppression of $N_3$ production increases the relative branching fraction $B_2$, tending instead to lower the $\epsilon_2$-dominated envelope. For $(3,100)$, the two dominant-source estimates intersect at $B_3/B_2\simeq0.557$, corresponding to $M_1\simeq2.8\times10^{10}\,\mathrm{GeV}$. Above this mass scale, the analytical estimate favors $\epsilon_2$ as the dominant contribution.
The ordering presented in Table~\ref{tab:epsEst} therefore characterizes the low-mass plateau regime, while the exact phase-space weights govern deviations from the plateau behavior near the spectrum-dependent kinematic endpoints.

\section{One delayed RHN}\label{sec:delayedN1-numeric}

In this section, we present a numerical analysis of the mixed-decay scenario with one delayed RHN species. With our chosen heavy-neutrino mass hierarchy, this scenario is characterized by $\Gamma_{N_1}\ll\Gamma_\phi<\min(\Gamma_{N_2},\Gamma_{N_3})$ and $K_1\ll1$. Following the analytical treatment in Sec.~\ref{sec:DelayedN1}, we distinguish three branches according to the cosmological evolution of $N_1$ after inflaton decay and the prompt decays of $N_2$ and $N_3$: $N_1$ matter domination before decay (dom), nonrelativistic decay before domination (decNR), and relativistic decay before domination (decR).

\subsection{Parameter space and constraints}

The parameter space is the same as that specified for the instantaneous-decay scenario in Sec.~\ref{sec:constraints},
$$
\mathcal{P}=\left\{m_{\mathrm{min}},M_1,r_2,r_3,x_{ij},y_{ij},T_\phi\right\},
\quad ij=12,13,23\,.
$$
Here, we trade the inflaton--RHN coupling $y_\phi$ for $T_\phi$, defined through $H(T_\phi)=\Gamma_\phi$. The main difference is that the reheating temperature is no longer directly determined by the inflaton decay rate but depends on the subsequent cosmological evolution of RHNs. Another difference is the appearance of the energy density ratio $R_D$ in the baryon yield expression in Eq.~\eqref{eq:YB-delayedN1-decaygen} for branches in which $N_1$ decays before domination. This is a derived quantity whose determination depends on the branch under consideration. The branch-dependent definitions of the reheating temperature and the expressions for $R_D$ immediately before $N_1$ decay are summarized in Table~\ref{tab:branch}.

\begin{table}
	\centering
	\caption{Reheating temperature and energy density ratio immediately before $N_1$ decay for the three branches of the delayed-$N_1$ scenario. }\label{tab:branch}
	\begin{tabular}{c| c c }
		\toprule\midrule
	Branch & Reheating temperature & $R_D$ \\
		\hline
	$N_1$ domination before decay (dom) & $T_{\mathrm{RH}}=T_{*1}$ & Derived from Eq.~\eqref{eq:RD-equality}\\
    Nonrelativistic decay before domination (decNR) &$T_{\mathrm{RH}}=T_{\mathrm{ins}}$ & Derived from Eq.~\eqref{eq:RD-equality}\\
    Relativistic decay before domination (decR) &$T_{\mathrm{RH}}=T_{\mathrm{ins}}$ & Derived from Eq.~\eqref{eq:RDinR}\\
		\bottomrule
	\end{tabular}
\end{table}

The delayed-$N_1$ scenario is subject to the same constraints discussed in Sec.~\ref{sec:constraints}, including the kinematic requirements for inflaton decay, perturbativity of the couplings, the non-resonance condition, and the requirement of no strong cancellations among the individual CP-asymmetry contributions:
\begin{align*}
M_3\le\frac{M_\phi}{2},
\quad
\max_{\alpha,i}|Y_{\alpha i}|\le\sqrt{4\pi},
\quad
0<y_\phi<\sqrt{4\pi},
\quad
\frac{2|M_i-M_j|}
{\Gamma_{N_i}^{0}+\Gamma_{N_j}^{0}}>10
\quad(i<j),
\quad
\mathcal{C}\leq 0.3 \,.
\end{align*}
We also require $\epsilon_{\mathrm{eff}}>0$ and $|\epsilon_i|<1$. In this scenario, the non-thermalization condition is imposed as $M_1>T_{\max}=T_{\mathrm{ins}}=B_{\mathrm{ins}}^{1/4}T_\phi$, where $T_{\mathrm{ins}}$ exceeds $T_{\mathrm{RH}}$ in the dom branch. The delayed decay of $N_1$ further requires the following conditions to be satisfied:
\begin{align}
\Gamma_{N_1}\ll \Gamma_\phi < \min \left\{\Gamma_{N_2}, \Gamma_{N_3}\right\},\quad K_1\ll 1\,.
\end{align}
The decay-rate hierarchy defining the delayed-$N_1$ scenario imposes both lower and upper bounds on $T_\phi$
\begin{align}
\sqrt{K_1\frac{2M_1}{M_\phi}} M_1 \ll T_\phi < \sqrt{\frac{2M_1}{M_\phi}} M_1\times\min \{ \sqrt{K_2 r_2} r_2, \sqrt{K_3 r_3} r_3 \}\,.
\end{align}
These bounds, together with those arising from non-thermalization and coupling perturbativity, constitute the branch-independent constraints on $T_\phi$.

In the dom branch, requiring $N_1$ to decay after becoming nonrelativistic yields
\begin{align}
T_\phi\ge\frac{M_\phi}{2}\sqrt{K_1}\,.\label{eq:Tphi-lowerBound-NR}
\end{align}
The requirement of $N_1$ domination before decay, given in Eq.~\eqref{eq:N1dom-K1}, further imposes a lower bound on $T_\phi$:
\begin{align}
T_\phi^\text{dom}>
\frac{M_\phi}{2}\sqrt{K_1}
\frac{B_{\rm ins}^{3/4}}{B_1}\,.\label{eq:Tphi-lowerBound-domination}
\end{align}

In the decNR branch, the heavy-neutrino mass ordering in Eq.~\eqref{eq:HNmassSpectrum} implies $B_{\rm ins}<2B_1$. Combined with the requirement of decay before domination, this restricts the physical range of $R_D$ to $1/2<R_D<1$. Following the cosmological evolution up to $N_1$ decay and applying energy conservation, we obtain
\begin{align}
T_\phi^\text{decNR}
=\frac{M_\phi}{2}\sqrt{K_1}\,
\frac{B_{\rm ins}^{3/4}R_D}
{B_1(1+R_D)^{1/4}},
\qquad
R_DB_{\rm ins}>B_1\,.\label{eq:Tphi-decNR}
\end{align}
Consequently, the decay history characterizing this branch requires
\begin{align}
\frac{M_\phi}{2}\sqrt{K_1}
<T_\phi^\text{decNR}<
\frac{M_\phi}{2}\sqrt{K_1}
\frac{B_{\rm ins}^{3/4}}{2^{1/4}B_1}\,.
\end{align}
Applying the non-thermalization condition $T_{\rm ins}<M_1$ and substituting the expression for $T_\phi$ from Eq.~\eqref{eq:Tphi-decNR}, we obtain
\begin{align}
m_{\min}^\text{decNR}<
m_*\left(\frac{2M_1}{M_\phi}\right)^2
\frac{\sqrt{1+R_D}\,B_1^2}
{R_D^2B_{\rm ins}^2}\,.
\end{align}

In the decR branch, the energy density ratio $R_D$ is determined solely by the branching fractions. The requirement that $N_1$ decay before becoming dominant therefore implies
\begin{align}
R_D=\frac{B_1}{B_{\rm ins}}<1
\quad\Longrightarrow\quad
B_{\rm ins}>B_1\,.
\end{align}
Within the adopted relativistic approximation, the requirements of delayed $N_1$ decay and decay while still relativistic impose the following bounds on $T_\phi$:
\begin{align}
\frac{M_\phi}{2}\sqrt{K_1}
\left(\frac{2M_1}{M_\phi}\right)^{3/2}
\le T_\phi^\text{decR}
\le\frac{M_\phi}{2}\sqrt{K_1}\,.\label{eq:Tphi-bound-decR}
\end{align}
The existence of such an interval therefore requires $M_1\ll M_\phi/2$.

The delayed-$N_1$ scenario differs from the instantaneous-decay scenario in its cosmological evolution. At the level of the CP asymmetries, the parameter dependence established in both the analytical and numerical analyses of Secs.~\ref{sec:CP-analytic} and \ref{sec:CP-numeric} remains valid, although the allowed regions of parameter space are scenario-dependent.

A final point worth emphasizing is that the requirement $K_1\ll1$ in the definition of this scenario is highly restrictive. Since $m_{\min}$ sets the lower bound on $K_i$, as shown in Eq.~\eqref{eq:Ki-lowerBound}, the condition $K_1\ll1$ requires $m_{\min}\ll m_*$, typically $m_{\min}\lesssim10^{-5}$ eV for $m_*\simeq1.1\times10^{-3}$ eV. Although lowering $m_{\min}$ has little impact on the CP asymmetries, as discussed in Sec.~\ref{sec:CP-numeric}, it can substantially enlarge the allowed parameter space in the delayed-$N_1$ scenario, in contrast to the instantaneous-decay scenario. Furthermore, $K_1\ll1$ forces the first column of the $R$ matrix to align closely with the lightest-neutrino mass eigenstate, approaching $(\pm1,0,0)^T$ for normal ordering ($(0,0,\pm1)^T$ for inverted ordering), thereby imposing nontrivial constraints on the complex rotation angles of $R$.

Taking normal ordering as an example, the relations $m_*K_1=\sum_j m_j|R_{j1}|^2$ and $\sum_j |R_{j1}|^2\geq1$ imply
\begin{align}
|R_{21}|^2+|R_{31}|^2
\leq \frac{m_*K_1-m_1}{m_2-m_1}\,.
\end{align}
Since $K_1\ll1$ requires $m_1\leq m_*K_1\ll m_*$, as follows from Eq.~\eqref{eq:mtLowerBound}, and $m_2\gg m_*K_1$, the first column of $R$ must be closely aligned with the lightest-neutrino mass eigenstate, approaching $(\pm1,0,0)^T$, independently of any constraints imposed on $K_2$ or $K_3$.
Using the parametrization of $R$ in Eq.~\eqref{eq:R-rotation}, we obtain the identity $R_{21}\pm iR_{31}=-e^{\mp i\omega_{23}}(s_{12}\pm i c_{12}s_{13})$, from which it follows that
\begin{align}
|s_{12}|^2+|c_{12}s_{13}|^2
&\leq e^{2|y_{23}|}\frac{m_*K_1-m_1}{m_2-m_1}\,,\\
|s_{12}+i\sigma c_{12}s_{13}|^2
&\leq 2e^{-2|y_{23}|}\frac{m_*K_1-m_1}{m_2-m_1}\,,
\end{align}
where $\sigma=\operatorname{sgn}(y_{23})$ in the second line for $y_{23}\neq0$. When the right-hand side of the first inequality is small, both $s_{12}$ and $s_{13}$ must be small. Consequently, $x_{12}$ and $x_{13}$ are confined to the vicinity of integer multiples of $\pi$, while $y_{12}$ and $y_{13}$ remain close to zero. For large $|y_{23}|$, however, sizable values of $s_{12}$ and $s_{13}$ are allowed provided that they satisfy the correlation $c_{12}s_{13}\simeq i\sigma s_{12}$, with the allowed deviation from this relation decreasing exponentially as $e^{-|y_{23}|}$.

\subsection{Numerical analysis}

In this section, we aim to determine the lower and upper reheating-temperature envelopes, $T_{\mathrm{RH}}^{\min,\max}(M_1)$, using constrained multistart optimization, following the procedure adopted in Sec.~\ref{sec:TRH}. We require the calculated baryon yield to reproduce the observed value, $Y_B^{\rm obs}=8.72\times10^{-11}$. The branch-dependent decay and entropy-production histories determine how this observational constraint enters the optimization.

In the dom branch,  $N_1$ becomes nonrelativistic and dominates the energy density before decaying. The objective function is therefore $T_{\mathrm{RH}}=M_1\sqrt{K_1}$, while agreement with the observed baryon asymmetry is imposed through Eq.~\eqref{eq:YB-delayedN1-dom}. Unlike in the instantaneous-decay scenario, the observed baryon yield constrains the $R$-matrix parameters rather than directly determining the reheating temperature. This equality constraint is explicitly enforced by projecting trial points onto its solution surface before acceptance. The remaining freedom in $T_\phi$ is accounted for by requiring a nonempty allowed interval, with lower bounds arising from delayed $N_1$ decay, nonrelativistic decay, and $N_1$ domination, and upper bounds arising from prompt $N_{2,3}$ decays, perturbativity of the inflaton coupling, and the non-thermalization condition $T_{\mathrm{ins}}<M_1$. 

In the decNR branch, $N_1$ decays nonrelativistically before becoming dominant, and the reheating temperature is given by $T_{\mathrm{RH}}=T_{\mathrm{ins}}$. The baryon yield in Eq.~\eqref{eq:YB-delayedN1-decay-NR} differs from that in the dom branch by an additional factor of $R_D/(1+R_D)$. At fixed $(m_{\min},M_1,r_2,r_3)$, the observed baryon yield determines $R_D$ algebraically for each trial set of $R$-matrix parameters, after which the nonrelativistic decay history fixes $T_\phi$ through Eq.~\eqref{eq:Tphi-decNR}.
Candidate points must satisfy $1/2<R_D<1$ and $R_D>B_1/B_{\mathrm{ins}}$, consistent with the requirements of nonrelativistic decay before domination. The optimizer then checks all imposed physical constraints and minimizes or maximizes the resulting $T_{\mathrm{RH}}$. Thus, only the six real parameters of the $R$ matrix enter as independent optimization variables. The parameter points defining the resulting envelopes are further validated through an independent numerical reconstruction of the energy-conservation relation.

In the decR branch, the radiation-like redshifting of $N_1$ implies $R_D=B_1/B_{\mathrm{ins}}$. This ratio depends solely on the heavy-neutrino masses and must satisfy $1/2<R_D<1$. Since $B_{\mathrm{ins}}(1+R_D)=1$, the baryon yield reduces to the instantaneous-decay expression with $T_\phi$ replacing $T_{\mathrm{RH}}$. Requiring agreement with the observed baryon asymmetry in Eq.~\eqref{eq:YB-delayedN1-decay-R} therefore yields
\begin{align}
T_\phi=\frac{2Y_B^{\mathrm{obs}}M_\phi}
{3c_{\mathrm{sph}}\epsilon_{\mathrm{eff}}},
\qquad
T_{\mathrm{RH}}=B_{\mathrm{ins}}^{1/4}T_\phi\,.\label{eq:Tphi-decR}
\end{align}
At fixed mass parameters, minimizing (maximizing) $T_{\mathrm{RH}}$ is equivalent to maximizing (minimizing) the positive quantity $\epsilon_{\mathrm{eff}}$. The optimization therefore uses $\epsilon_{\mathrm{eff}}$ directly as the objective function and reformulates the relevant inequalities accordingly, avoiding numerical singularities associated with $1/\epsilon_{\mathrm{eff}}$. The consistency of relativistic decay is checked by requiring $(2M_1/M_\phi)x_D\ll1$, where $x_D=a_D/a_\phi=(\Gamma_\phi/\Gamma_{N_1}^{\mathrm{prod}})^{1/3}$ with $a$ being the scale factor. The temperatures associated with the delayed decay of $N_1$ are evaluated separately for consistency checks and should be distinguished from the reheating temperature $T_{\mathrm{RH}}=T_{\mathrm{ins}}$ being optimized.

For the same reasons discussed in Sec.~\ref{sec:TRH}, we adopt normal ordering and a fixed benchmark value of $m_{\min}=10^{-12}\,\mathrm{eV}$ in our numerical analysis. Although lightest-neutrino masses of $10^{-5}\,\mathrm{eV}$ and $10^{-12}\,\mathrm{eV}$ are practically indistinguishable from $m_{\min}=0$ in current and foreseeable experiments, their impact on the viable parameter space of the delayed-$N_1$ scenario can be substantial, since $m_{\min}$ determines the lower bound on $K_1$. It should be emphasized that the reheating-temperature boundaries governed by this lower bound can be further lowered by adopting a smaller value of $m_{\min}$.

\subsubsection{The dom branch}

\begin{figure}[t!]
\centering
\includegraphics[width=\textwidth]{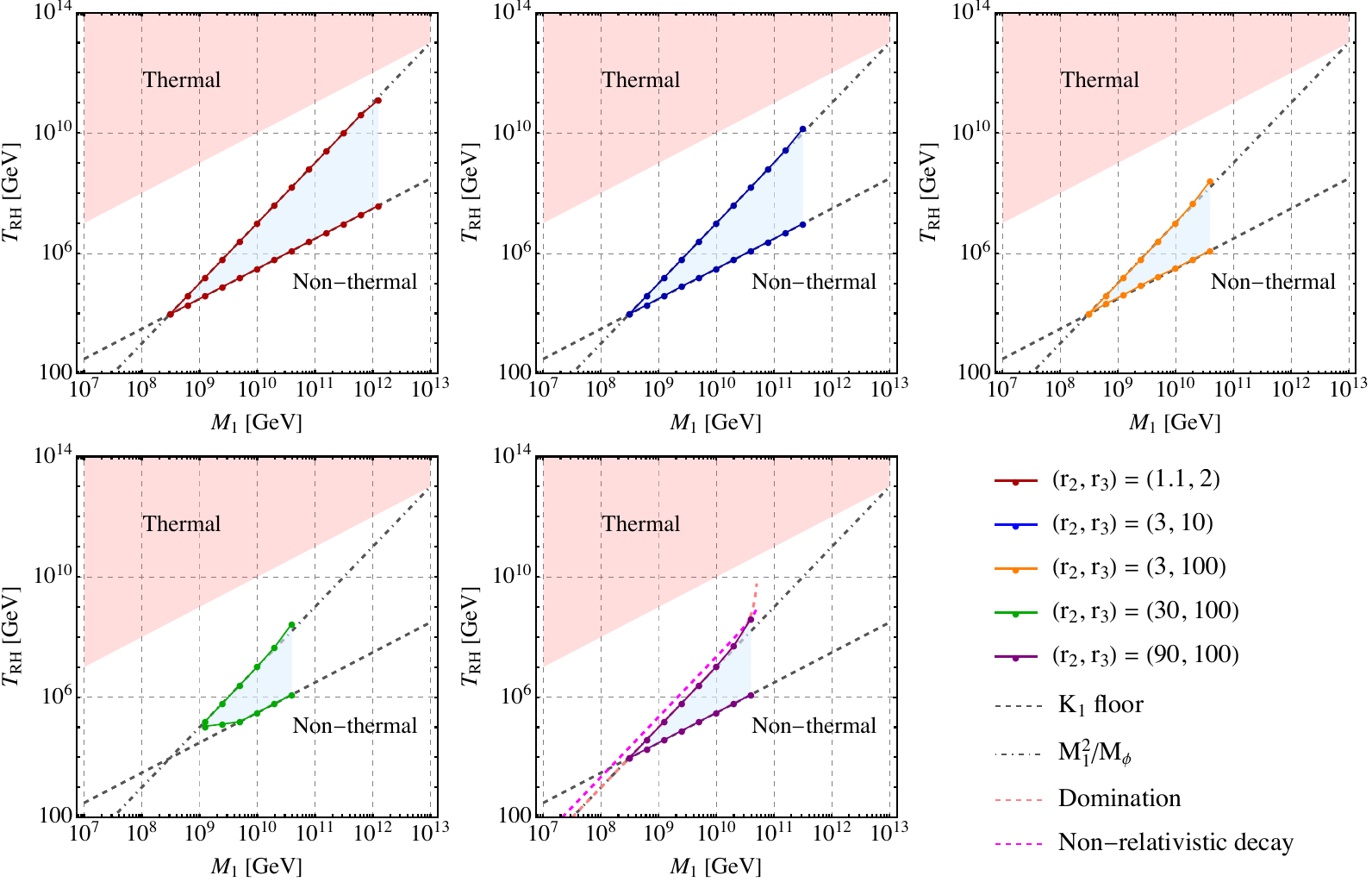}
\caption{Reheating-temperature envelopes for the dom branch of the delayed-$N_1$ scenario. The points represent the lower and upper bounds, $T_{\mathrm{RH}}^{\min,\max}$, evaluated on a grid of $M_1$ values for five representative choices of $(r_2,r_3)$, distinguished by color, with $m_{\min}=10^{-12}\,\mathrm{eV}$. The light-red shaded region corresponds to $T_{\mathrm{RH}}>M_1$, where RHNs may thermalize for sufficiently large $K$, while the light-blue region denotes the viable parameter space for non-thermal leptogenesis, consistent with the observed baryon yield and the neutrino mass-squared differences measured in oscillation experiments. The dashed gray line denotes the lower bound on $T_{\mathrm{RH}}$ derived from $K_1^{\min}$. The dashed pink and magenta curves represent the upper bounds imposed by the requirements of $N_1$ domination and nonrelativistic decay, respectively. The dot-dashed gray line corresponds to the low-mass asymptotic behavior of the domination curve.
 }
\label{fig:TrhvM1dom}
\end{figure}
The reheating-temperature envelopes for the dom branch of the delayed-$N_1$ scenario are shown in Fig.~\ref{fig:TrhvM1dom}. The viable parameter space is smaller than that of the instantaneous-decay scenario. Most points on the upper envelope, $T_{\mathrm{RH}}^{\max}$, closely follow the curve $T_{\mathrm{RH}}=M_1^2/M_\phi$, whereas the lower envelope, $T_{\mathrm{RH}}^{\min}$, is governed by the lower bound on $K_1$.

We first examine the upper reheating-temperature envelope, $T_{\mathrm{RH}}^{\max}$. Combining the lower bound on $T_\phi$ arising from the requirement of nonrelativistic decay in Eq.~\eqref{eq:Tphi-lowerBound-NR} with the upper bound imposed by the non-thermalization condition $T_{\mathrm{ins}}<M_1$, we obtain
\begin{align}
\sqrt{K_1}<
\frac{2M_1}{M_\phi B_{\mathrm{ins}}^{1/4}}\,.
\end{align}
Similarly, combining the lower bound on $T_\phi$ required for $N_1$ domination in Eq.~\eqref{eq:Tphi-lowerBound-domination} with the non-thermalization condition yields
\begin{align}
\sqrt{K_1}<
\frac{2M_1}{M_\phi}\frac{B_1}{B_{\mathrm{ins}}}\,.
\end{align}
Since $T_{\mathrm{RH}}=M_1\sqrt{K_1}$, these two inequalities, together with the imposed upper bound $K_1\leq0.01$, lead to the following necessary upper bound on the reheating temperature:
\begin{align}
T_{\mathrm{RH}}^{\mathrm{dom}}\leq
\min\!\left\{
0.1M_1,\,
\frac{2M_1^2B_1}{M_\phi B_{\mathrm{ins}}},\,
\frac{2M_1^2}{M_\phi B_{\mathrm{ins}}^{1/4}}
\right\}\,.
\end{align}
The first bound follows from the requirement $K_1\ll1$, for which we adopt $K_1\leq0.01$, while the second and third arise from the requirements of $N_1$ domination and nonrelativistic decay, respectively. In the limit $M_i\ll M_\phi$, where $B_i\simeq1/3$, the domination constraint reduces to $T_{\mathrm{RH}}<M_1^2/M_\phi$, which is shown as a reference curve in all five panels of Fig.~\ref{fig:TrhvM1dom}.

In the fifth panel, we also show the full curves associated with the domination and nonrelativistic decay constraints. The latter lies slightly above the former, with the two curves converging at large $M_1$. The last point on the upper envelope follows the full domination curve, which deviates from its low-mass asymptotic behavior, $M_1^2/M_\phi$. A similar feature is observed for the last point in the fourth panel, corresponding to $(r_2,r_3)=(30,100)$. In contrast, for $(r_2,r_3)=(1.1,2)$, the last point lies slightly below the $M_1^2/M_\phi$ reference curve, as the upper bound $T_{\mathrm{RH}}\leq0.1M_1$ becomes more restrictive.

The lower reheating-temperature envelope is governed by the lightest-neutrino mass, provided that the attainable CP asymmetry is sufficient to reproduce the observed baryon yield. For $m_{\min}=10^{-12}\,\mathrm{eV}$, the lower bound on $K_1$ in Eq.~\eqref{eq:Ki-lowerBound} gives $K_1^{\min}=9.35\times10^{-10}$. The corresponding lower bound on the reheating temperature is
\begin{align}
T_{\mathrm{RH}}^{\mathrm{dom}}\geq3.06\times10^{-5}M_1\,,
\end{align}
which is shown by the dashed gray lines in Fig.~\ref{fig:TrhvM1dom}. All points on the lower envelope closely follow this bound, except for the first two points for $(r_2,r_3)=(30,100)$. These two points lie above the light-neutrino mass floor because the attainable CP asymmetries at smaller heavy-neutrino masses are insufficient to reproduce the observed baryon yield at $K_1=m_{\min}/m_*$. At this floor, $\epsilon_1=0$ independently of $M_1$, while the remaining contributions from $N_2$ and $N_3$ increase with the heavy-neutrino mass scale and become sufficient for successful leptogenesis at larger $M_1$. The first two points therefore require larger values of $K_1$, which increase the $\sqrt{K_1}$ factor in the baryon yield and allow an additional CP-asymmetry contribution from $N_1$. The corresponding minimum-temperature solutions approach the $N_2$--$N_3$ non-resonance boundary, which limits the enhancement of the CP asymmetries through large imaginary rotation angles. At larger $M_1$, however, sufficient asymmetry can already be generated at the intrinsic $K_1$ floor.

\subsubsection{The decNR branch}

\begin{figure}[t!]
\centering
\includegraphics[width=\textwidth]{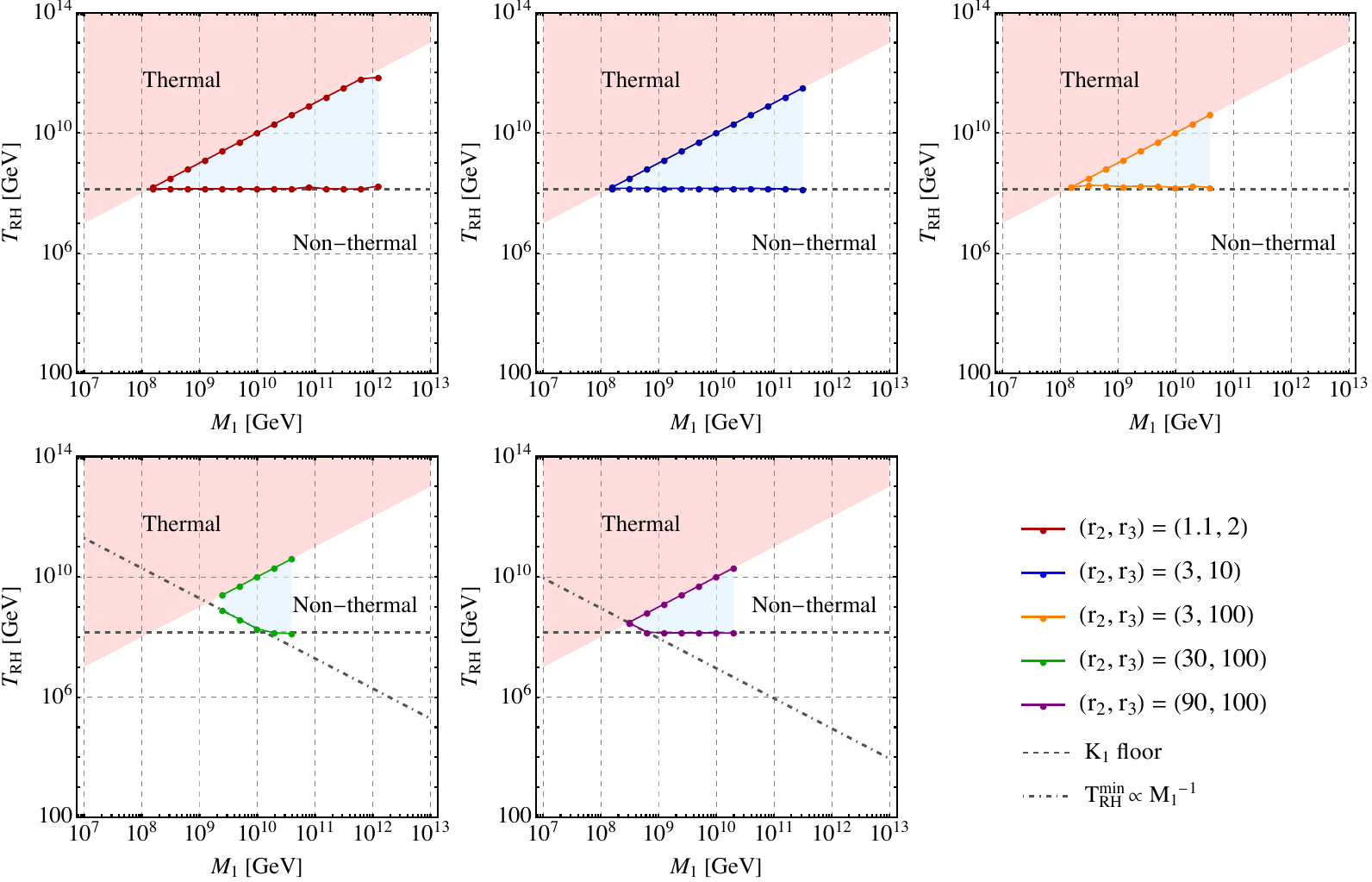}
\caption{Reheating-temperature envelopes for the decNR branch of the delayed-$N_1$ scenario. The points represent the lower and upper bounds, $T_{\mathrm{RH}}^{\min,\max}$, evaluated on a grid of $M_1$ values for five representative choices of $(r_2,r_3)$, distinguished by color, with $m_{\min}=10^{-12}\,\mathrm{eV}$. The light-red shaded region corresponds to $T_{\mathrm{RH}}>M_1$, where RHNs may thermalize for sufficiently large $K$, while the light-blue region denotes the viable parameter space for non-thermal leptogenesis, consistent with the observed baryon yield and the neutrino mass-squared differences measured in oscillation experiments. The dashed gray line denotes the lower bound on $T_{\mathrm{RH}}$ derived from $K_1^{\min}$. The dot-dashed gray line represents the inverse-mass scaling $T_{\mathrm{RH}}^{\min}\propto M_1^{-1}$ given in Eq.~\eqref{eq:TRHmin-M1inverse}.
 }
\label{fig:TrhvM1decNR}
\end{figure}

The reheating-temperature envelopes for the decNR branch of the delayed-$N_1$ scenario are shown in Fig.~\ref{fig:TrhvM1decNR}. The viable parameter space is comparable in size to that of the dom branch but substantially smaller than that of the instantaneous-decay scenario. Most $T_{\mathrm{RH}}^{\max}$ points closely follow the boundary $T_{\mathrm{RH}}=M_1$, whereas the lower envelope, $T_{\mathrm{RH}}^{\min}$, exhibits distinct features. To understand these results, we express the reheating temperature using Eq.~\eqref{eq:Tphi-decNR} as 
\begin{align}
T_\text{RH}^\text{decNR}
=\frac{M_\phi}{2}\sqrt{K_1}\,
\frac{B_{\rm ins}R_D}
{B_1(1+R_D)^{1/4}}\,.\label{eq:TRH-decNR}
\end{align}
$R_D/(1+R_D)^{1/4}$ increases with $R_D$. The decay history requires
\begin{align}
\max\left\{\frac{1}{2},\frac{B_1}{B_\text{ins}}\right\}<R_D<1\,. 
\end{align}
In the limit $M_i\ll M_\phi$, $B_i\simeq 1/3$. For $m_{\min}=10^{-12}~\mathrm{eV}$, the lower bound on $K_1$ in Eq.~\eqref{eq:Ki-lowerBound} gives $K_1^{\min}=9.35\times10^{-10}$. The upper bound follows from the requirement $K_1\ll1$, for which we adopt $K_1\leq0.01$. Combining these results, we obtain the following upper bound on the reheating temperature:
\begin{align}
T_\text{RH}^\text{decNR}<\min \left\{ M_1,0.1\frac{M_\phi}{2}\frac{B_\text{ins}}{B_12^{1/4}}\right\}\,.
\end{align}
For $(r_2,r_3)=(1.1,2)$, the non-thermalization condition $T_{\mathrm{RH}}<M_1$ determines the upper envelope up to $M_1\simeq7.9\times10^{11}\,\mathrm{GeV}$, beyond which the upper envelope is governed by the conditions $K_1=0.01$ and $R_D\to1$. For the remaining benchmark spectra, the upper envelope is set by the non-thermalization boundary throughout the scanned mass range.
Similar considerations lead to the following lower bound on the reheating temperature:
\begin{align}
T_\text{RH}^\text{decNR}\geq \frac{M_\phi}{2}\sqrt{K_1^{\min}} \frac{1}{(3/2)^{1/4}} \simeq 1.38\times 10^8~\text{GeV}\,,\label{eq:TRHfloor-decNR}
\end{align}
which corresponds to the $K_1$ floor and is shown as a dashed gray line in Fig.~\ref{fig:TrhvM1decNR}. This bound accounts for most of the lower-envelope behavior. For $(r_2,r_3)=(1.1,2)$, the last point on the lower envelope rises due to the delayed-decay requirement. In contrast, the first few points for $(r_2,r_3)=(30,100)$ and $(90,100)$ exhibit noticeable deviations from Eq.~\eqref{eq:TRHfloor-decNR}. At these points, the CP asymmetry generated by the promptly decaying RHNs is insufficient to reproduce the observed baryon yield at $K_1^{\min}$, requiring larger values of $K_1$. 

The approximate scaling $T_{\mathrm{RH}}^{\min}\propto M_1^{-1}$ observed in this region originates from the attainable CP asymmetry. For these configurations, the effective asymmetry, $\epsilon_{\mathrm{eff}}=\sum_i B_i\epsilon_i$, is dominated by the contributions from the prompt decays of $N_2$ and $N_3$. At fixed heavy-neutrino mass ratios and $R$-matrix parameters, the loop functions are independent of $M_1$, and the CP asymmetries scale linearly with $M_1$. The prompt contribution approaches its asymptotic value as the imaginary part of the complex rotation angle mixing the second and third columns of $R$ becomes sufficiently large. Such a rotation leaves the first column of $R$, and hence $K_1$, unchanged. The asymptotic magnitude of this contribution
\begin{align}
\epsilon_{\rm eff}\simeq
\frac{(m_3-m_2)M_1}{8\pi v^2}
\left|B_2r_3g\!\left(\frac{r_3^2}{r_2^2}\right)
-B_3r_2g\!\left(\frac{r_2^2}{r_3^2}\right)\right|
\end{align}
gives $\epsilon_{\rm eff}\simeq C M_1$, with $C\simeq7.63\times10^{-16}\,\mathrm{GeV}^{-1}$ for $(r_2,r_3)=(30,100)$ and $1.64\times10^{-14}\,\mathrm{GeV}^{-1}$ for $(r_2,r_3)=(90,100)$.
Requiring agreement with the observed baryon asymmetry then determines the reheating temperature through 
\begin{align}
T_{\rm RH}^\text{decNR}
=\frac{2Y_B^{\rm obs}m_\phi}{3c_{\rm sph}\epsilon_{\rm eff}}
B_{\rm ins}(1+R_D)^{3/4},
\end{align}
At these low masses, $B_i\simeq1/3$, while the minimizing solutions lie close to the lower history boundary, $R_D\simeq1/2$. The factor multiplying $1/\epsilon_{\rm eff}$ is therefore nearly constant, approximately $1.482\times10^3\,\mathrm{GeV}$. Consequently,
\begin{align}
T_{\rm RH}^{\text{decNR},\min}\simeq
\begin{cases}
1.94\times10^{18}\,\mathrm{GeV}^2/M_1,&(r_2,r_3)=(30,100),\\
9.06\times10^{16}\,\mathrm{GeV}^2/M_1,&(r_2,r_3)=(90,100).
\end{cases}\label{eq:TRHmin-M1inverse}
\end{align}
These estimates are shown as dot-dashed gray lines in Fig.~\ref{fig:TrhvM1decNR} and reproduce the numerical trend.

Combining Eq.~\eqref{eq:TRHfloor-decNR} with the non-thermalization condition $T_{\mathrm{RH}}<M_1$ yields a lower bound of $M_1\geq1.38\times10^8\,\mathrm{GeV}$. Accordingly, the first accepted grid point for the first three benchmark spectra is at $M_1=1.58\times10^8\,\mathrm{GeV}$. For the remaining two spectra, the lower endpoint in $M_1$ is determined by the intersection of the estimated $M_1^{-1}$ lower envelope with the non-thermalization boundary.

As $M_1$ increases, phase-space suppression increasingly reduces the inflaton branching fractions into the heavier RHNs. Since nonrelativistic decay before domination requires
\begin{align}
R_D\frac{B_{\mathrm{ins}}}{B_1}>1,\qquad R_D<1\,,
\end{align}
a necessary condition is $B_{\mathrm{ins}}/B_1>1$. This condition determines the upper endpoints of the latter four benchmark spectra, whereas for $(r_2,r_3)=(1.1,2)$, the delayed-decay constraint becomes restrictive at a lower mass scale.

\subsubsection{The decR branch}

\begin{figure}[t!]
\centering
\includegraphics[width=\textwidth]{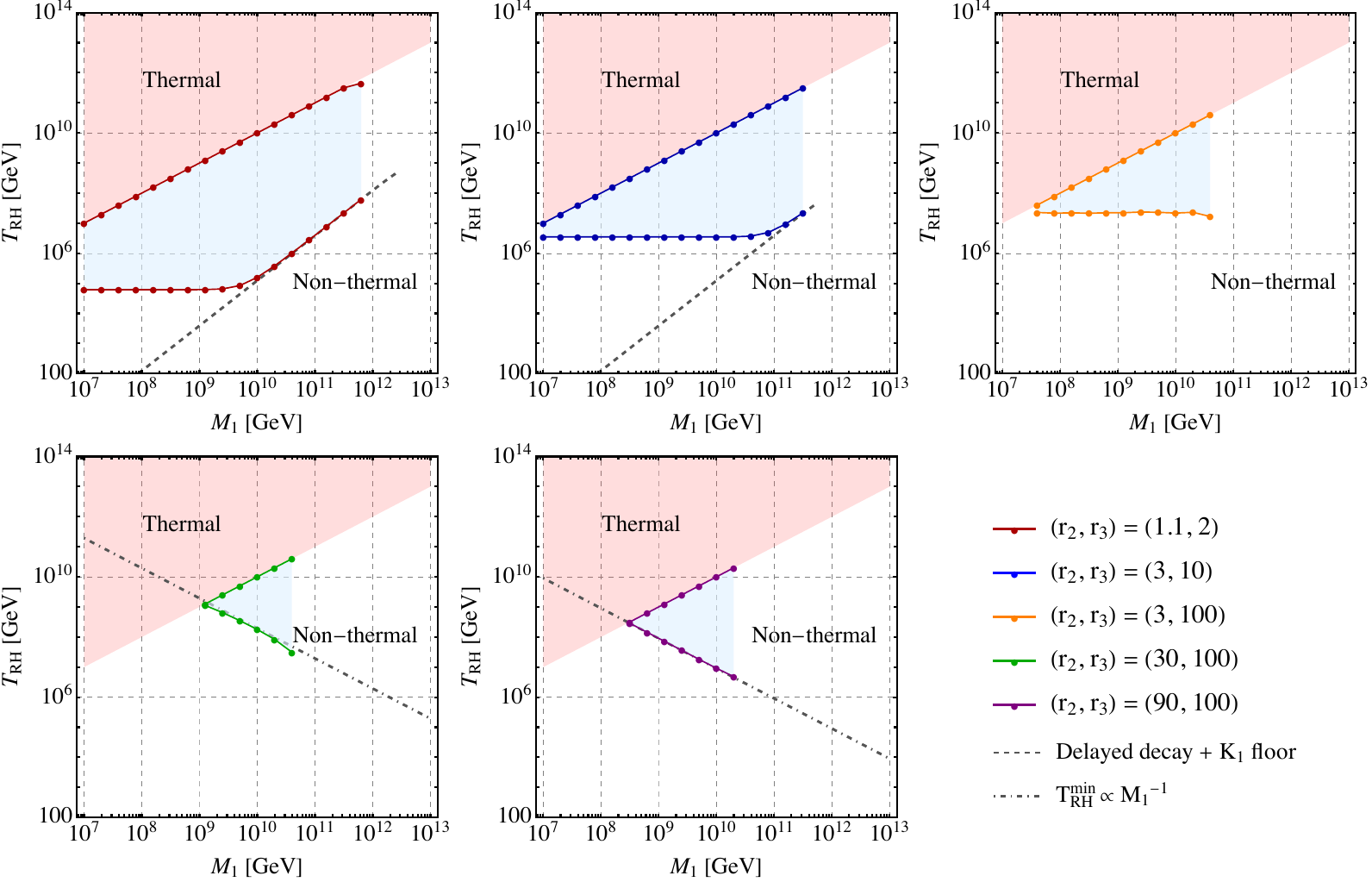}
\caption{Reheating-temperature envelopes in the decR branch of the one delayed RHN scenario. The points represent the lower and upper bounds, $T_{\mathrm{RH}}^{\min,\max}$, evaluated on a grid of $M_1$ values for five representative choices of $(r_2,r_3)$, distinguished by color, with $m_{\min}=10^{-12}\,\mathrm{eV}$. The light-red shaded region corresponds to $T_{\mathrm{RH}}>M_1$, where RHNs may thermalize for sufficiently large $K$, while the light-blue region denotes the viable parameter space for non-thermal leptogenesis, consistent with the observed baryon yield and the neutrino mass-squared differences measured in oscillation experiments. The dashed gray line denotes the lower bound on $T_{\mathrm{RH}}$ obtained by imposing the delayed-decay condition at $K_1=K_1^{\min}$. The dot-dashed gray line represents the inverse-mass scaling $T_{\mathrm{RH}}^{\min}\propto M_1^{-1}$ given in Eq.~\eqref{eq:TRHmin-M1inverse}.
 }
\label{fig:TrhvM1decR}
\end{figure}
The reheating-temperature envelopes for the decR branch of the delayed-$N_1$ scenario are shown in Fig.~\ref{fig:TrhvM1decR}. The viable parameter space is slightly larger than those of the dom and decNR branches, but remains smaller than that of the instantaneous-decay scenario.

The upper reheating-temperature envelope is primarily governed by the non-thermalization condition $T_{\mathrm{ins}}=T_{\mathrm{RH}}<M_1$. An additional upper bound arises from the requirement of relativistic decay in Eq.~\eqref{eq:Tphi-bound-decR}, together with $K_1\leq0.01$. Combining these two constraints, we obtain
\begin{align}
T_{\mathrm{RH}}^{\mathrm{decR}}<
\min\left\{M_1,\,
0.05\,B_{\mathrm{ins}}^{1/4}M_\phi\right\}\,.
\end{align}
Most points on the upper envelope closely follow the non-thermalization boundary $T_{\mathrm{RH}}=M_1$. For $(r_2,r_3)=(1.1,2)$, however, the second bound becomes more restrictive at $M_1\simeq4.5\times10^{11}\,\mathrm{GeV}$. Beyond this mass scale, the upper envelope is governed by the relativistic-decay condition with $K_1$ saturating its upper bound of $0.01$.

For the lower envelope, minimizing $T_{\mathrm{RH}}$ is equivalent to maximizing the positive branching-weighted CP asymmetry $\epsilon_{\mathrm{eff}}$, as follows from Eq.~\eqref{eq:Tphi-decR}, in close analogy with the instantaneous-decay scenario. The lower envelope is therefore not necessarily determined by a direct constraint on the reheating temperature. Instead, the nearly flat plateaus observed in the first three panels of Fig.~\ref{fig:TrhvM1decR} originate from the non-resonance constraint. At fixed mass ratios $(r_2,r_3)$, this constraint restricts the relevant Yukawa combinations to a region independent of the overall heavy-neutrino mass scale. Consequently, the maximum attainable $\epsilon_{\mathrm{eff}}$ becomes approximately independent of $M_1$, giving rise to a nearly constant minimum reheating temperature.

The rising portions of $T_{\mathrm{RH}}^{\min}$ in the first two panels can be understood from the interplay between the delayed-decay requirement and the lower bound on $K_1$. The former requires $\Gamma_{N_1}\ll\Gamma_\phi$, which we implement numerically as $\Gamma_{N_1}\leq0.01\,\Gamma_\phi$. This yields
\begin{align}
T_\phi^2\geq 100 K_1 \frac{2M_1^3}{M_\phi}\,.
\end{align}
Evaluating this inequality at $K_1=K_1^{\min}$ and expressing it in terms of the reheating temperature, we obtain
\begin{align}
T_{\mathrm{RH}}^{\mathrm{decR}}\geq
B_{\mathrm{ins}}^{1/4}
\sqrt{200K_1^{\min}\frac{M_1^3}{M_\phi}}\,,
\end{align}
which is shown as the dashed gray curve in Fig.~\ref{fig:TrhvM1decR}.
This bound explains the approximate $T_{\mathrm{RH}}^{\min}\propto M_1^{3/2}$ scaling observed in the rising portions of the lower envelope.

In contrast, for $(r_2,r_3)=(30,100)$ and $(90,100)$, the lower envelopes decrease with increasing $M_1$ and are governed by the attainable CP asymmetries, with the non-resonance constraint generally remaining unsaturated. For large mass ratios $r_2$ and $r_3$, the boost-enhanced contribution from $N_1$ is suppressed, while the contributions from the promptly decaying $N_2$ and $N_3$ dominate. Their CP asymmetries approach asymptotic values proportional to $M_1$ in the large-boost regime. Consequently, we recover the scaling relation $T_{\mathrm{RH}}^{\min}\propto M_1^{-1}$ in Eq.~\eqref{eq:TRHmin-M1inverse}, as discussed previously.

The upper endpoints of the viable mass range are determined by the required decay history and the mass dependence of the inflaton branching fractions. For $(r_2,r_3)=(1.1,2)$, increasing $M_1$ reduces the initial Lorentz boost of $N_1$, narrowing the parameter range in which its decay can be both delayed and relativistic. Compatibility between these two requirements imposes $(2M_1/M_\phi)^3\leq0.01$. For the remaining four benchmark spectra, a more restrictive bound arises from the phase-space suppression of inflaton decays into the heavier, promptly decaying RHNs. This suppression increases $R_D=B_1/(B_2+B_3)$ toward unity, beyond which the assumed decR decay history is no longer viable. This explains the smaller upper mass limits for benchmark spectra with larger heavy-neutrino mass ratios. 

\section{Conclusions}\label{sec:conclusion}
In this work, we extend our previous studies of the connection between inflation and neutrino physics through non-thermal leptogenesis~\cite{Zhang:2023oyo,Zhang:2025jfh} to the case of three generations of RHNs. We establish the conditions for non-thermal leptogenesis, revisit the non-thermal limits in the single-generation case, and systematically classify the possible decay scenarios in the three-generation framework. For the viable mixed-decay scenario involving a single delayed RHN, we analyze the cosmological evolution and derive analytical expressions for the baryon yield in each of the three possible branches. For both the instantaneous-decay and delayed-$N_1$ scenarios, we determine the allowed range of the reheating temperature, $T_\text{RH}^{\min,\max}$, through numerical optimization over the $R$-matrix parameters at discrete values of $M_1$, fixing $m_{\min}$ and considering five benchmark choices of $(r_2,r_3)$ representative of different heavy-neutrino mass hierarchies.

We find that, when all three RHN generations are taken into account, compatibility with neutrino oscillation data excludes both the fully delayed-decay scenario and the mixed-decay scenario involving two delayed RHNs and one promptly decaying RHN. Further requiring agreement with the observed baryon yield constrains the viable range of the reheating temperature, as shown in Figs.~\ref{fig:TrhvmN}, \ref{fig:TrhvM1dom}, \ref{fig:TrhvM1decNR}, and \ref{fig:TrhvM1decR}. These results can be interpreted in comparison with the single-generation results presented in Fig.~\ref{fig:4limits}. The instantaneous-decay scenario constitutes the three-generation generalization of the non-thermal limits illustrated in the left panel of Fig.~\ref{fig:4limits}, whereas the dom branch of the delayed-$N_1$ scenario is more closely related to the RHN dominance limit shown in the right panel. Despite qualitative similarities in the overall shapes of the viable regions, the allowed range of $T_\text{RH}$ at a given $M_1$ differs substantially, as do the physical constraints governing the reheating-temperature envelopes.

The physical constraints governing the reheating-temperature envelopes differ among the decay scenarios. In the instantaneous-decay scenario, $T_\text{RH}^{\max}$ is primarily determined by the non-thermalization condition $T_\text{RH}<M_1$, whereas $T_\text{RH}^{\min}$ is governed by the non-resonance condition, which can impose a more restrictive bound on the CP asymmetries than perturbativity. In the delayed-$N_1$ scenario, the upper envelope is predominantly determined by the non-thermalization condition in the decNR and decR branches, while the requirement of $N_1$ domination plays the dominant role in the dom branch.
The lower envelopes in the delayed-$N_1$ scenario are governed by the interplay between the lower bound on $K_1$, the attainable CP asymmetries, and the delayed-decay requirement. The dominant constraint depends sensitively on both the absolute heavy-neutrino mass scale and the mass ratios. When sufficient CP asymmetry can be generated, the lower envelopes in the dom and decNR branches approach their respective $K_1$ floors. For $r_2,r_3\gg1$, the contribution from $N_1$ is suppressed, and the effective CP asymmetry is dominated by the contributions from $N_2$ and $N_3$. The attainable CP asymmetry in this regime scales approximately linearly with $M_1$, giving rise to the $T_\text{RH}^{\min}\propto M_1^{-1}$ behavior observed in both the decNR and decR branches. In the decR branch with mildly hierarchical mass spectra, the lower bound arising from the delayed-decay requirement evaluated at $K_1=K_1^{\min}$ scales approximately as $M_1^{3/2}$ and eventually overtakes the non-resonance-induced lower bound as $M_1$ increases.

Incorporating the contributions from all three RHN generations provides a more realistic and phenomenologically consistent framework, enabling direct connections between non-thermal leptogenesis and neutrino observables measured in oscillation experiments. As we have demonstrated, although the light-neutrino mixing parameters do not explicitly enter the unflavored CP asymmetries, the measured neutrino mass-squared differences alone can exclude certain decay scenarios, even before imposing the observed baryon yield. Further requiring successful baryogenesis allows us to establish the reheating-temperature envelopes without specifying a particular inflationary potential or neutrino flavor model. These results provide a more predictive framework for non-thermal leptogenesis and offer opportunities to test its viability against future cosmological observations and neutrino experiments.

The present study relies on the assumptions of negligible washout and instantaneous inflaton decay. Relaxing either assumption may modify the quantitative boundaries of the viable parameter space, without necessarily altering the qualitative picture established in this work. Given the simplicity, physical motivation, and testability of the framework, several directions merit further investigation, including a more refined treatment of the cosmological evolution, non-instantaneous inflaton decay, non-perturbative production, the inclusion of flavor effects, and a closer connection to inflationary dynamics. We leave these topics to future work, while anticipating that forthcoming cosmological observations and neutrino experiments will provide further opportunities to test the framework.

\section*{Acknowledgements}
This work is supported by National Natural Science Foundation of China under grant No.12305116, Start-up Funds for Young Talents of Hebei University (No.521100223012). XYZ is also supported by the China Scholarship Council (CSC).

\appendix

\section{Perturbativity considerations for the $R$ matrix}

The $R$ matrix is parameterized in complex rotations $\omega_{ij}=x_{ij}+y_{ij}$ in Eq.~\eqref{eq:R-rotation}. In general, $x_{ij}$ in $[0,2\pi]$ while the imaginary parts $y_{ij}$ are unbound. As the $R$ matrix parametrizes the Yukawa couplings, which should subject to perturbativity. This consideration will inturn put constraints on $R$ matrix~\cite{Casas:2010wm}. First consider 
\begin{align}
\text{Tr} \left(Y^\dagger Y\right) =\sum_i \sum_\alpha |Y_{\alpha i}|^2 \leq 3 y_\text{max}^2\,, \label{eq:Yupperb}
\end{align}
where $y_\text{max}$ is considered to be the maximum one of $\sum_\alpha |Y_{\alpha i}|$. Using the parameterization of Eq.\eqref{eq:Y-CI}, the same quantity is
\begin{align}
\text{Tr} \left(Y^\dagger Y\right) &= \frac{1}{v^2}\text{Tr} \left( D_N^{1/2} R^\dagger D_\nu R D_N^{1/2} \right) \nonumber\\
&=\frac{1}{v^2} \sum_{i,j} M_j m_i |R_{ij}|^2 \nonumber \\
&\geq \frac{M_j m_i}{v^2} |R_{ij}|^2 \,, \label{eq:Ylowerb}
\end{align}
where in the last step we use the fact that each summed term is non-negative. Combining it with Eq.\eqref{eq:Yupperb}, one gets~\cite{Casas:2010wm}
\begin{align}
|R_{ij}|^2 \leq \frac{3 v^2 y_\text{max}^2}{m_i M_j }\,,\label{eq:Rbound}
\end{align}
which shows that perturbativity bound on $R$ is entry-dependent.

$|R_{ij}|^2$ parameterized in complex rotations has terms like $|\cos(x_{ij}+i y_{ij})|^2$ or  $|\sin(x_{ij}+i y_{ij})|^2$
\begin{align}
|\cos(x_{ij}+i y_{ij})|^2=\cos^2 x_{ij} + \sinh^2 y_{ij} \xrightarrow[]{\text{large}~y_{ij}} \frac{1}{4} e^{2|y_{ij}|} \,,\\
|\sin(x_{ij}+i y_{ij})|^2=\sin^2 x_{ij} + \sinh^2 y_{ij} \xrightarrow[]{\text{large}~y_{ij}} \frac{1}{4} e^{2|y_{ij}|} \,.
\end{align}
As a result, the upper limit will be translated to $y_{ij}$. We can start with the simplest term $R_{13}$ following the parameterization in Eq.~\eqref{eq:R-rotation}
\begin{align}
|R_{13}|^2=|\sin (x_{13}+i y_{13})|^2 \xrightarrow[]{\text{large}~y_{13}} \frac{1}{4} e^{2|y_{13}|} \leq \frac{3v^2y_\text{max}^2}{m_1M_3}\,,
\end{align}
which leads to
\begin{align}
|y_{13}|\leq \frac{1}{2} \text{ln} \frac{12v^2y_\text{max}^2}{m_1M_3}\,.\label{eq:y13bound}
\end{align}
To find the limit for $y_{23}$, we use
\begin{align}
|R_{23}|^2+|R_{33}|^2&=|\sin \omega_{23} \cos \omega_{13}|^2 + |\cos \omega_{23} \cos \omega_{13}|^2 \nonumber\\
&=(1+2\sinh^2 y_{23})(\cos^2x_{13}+\sinh^2 y_{13}) \nonumber\\
&\leq \frac{3 v^2 y_\text{max}^2}{m_2 M_3 } + \frac{3 v^2 y_\text{max}^2}{m_3 M_3 }\,.
\end{align}
Taking the conservative limit, we find
\begin{align}
    |y_{23}|\leq \frac{1}{2} \text{ln} \left[12y_\text{max}^2 \left(\frac{v^2}{m_2M_3}+\frac{v^2}{m_3M_3} \right)\right]\,.\label{eq:y23bound}
\end{align}
Same procedures for $y_{12}$ gives
\begin{align}
    |y_{12}|\leq \frac{1}{2} \text{ln} \left[12y_\text{max}^2 \left(\frac{v^2}{m_1M_1}+\frac{v^2}{m_1M_2} \right)\right]\,.\label{eq:y12bound}
\end{align}
As shown, perturbativity requirements impose different bounds on different $y_{ij}$, which is actually a natural result from universal perturbativity considerations.
A uniform scan in $y_{ij}$ is not uniform in Yukawas, which may cause the ``optical illusion" effect as detailed in ~\cite{Casas:2010wm}.
Note that Eqs.~\eqref{eq:y13bound}, \eqref{eq:y23bound}, and \eqref{eq:y12bound} are derived from perturbativity considerations in the large $y_{ij}$ limit, which serves as a necessary but not sufficient condition for perturbativity. As a result, they should be viewed as setting a sound scanning volume for perturbativity, while the perturbativity condition itself should be imposed as a consistency and safety check.

\bibliographystyle{JHEP}

\providecommand{\href}[2]{#2}\begingroup\raggedright\endgroup

\end{document}